\RequirePackage{silence}
\documentclass[a4paper,fleqn]{cas-dc}

\usepackage{booktabs}
\usepackage{hyperref}
\usepackage{xurl}
\usepackage{amsmath,amssymb}
\usepackage{graphicx}
\usepackage{listings}
\usepackage{xcolor}
\usepackage{pgfplots}
\usepgfplotslibrary{groupplots}
\pgfplotsset{compat=1.17}

\usepackage[numbers,sort&compress]{natbib}

\graphicspath{{figures/}}
\ExplSyntaxOn
\RenewDocumentEnvironment { PrelimsAbstract } { O{} }
  {
    \parindent=0pt
    { \fontsize{14pt}{16pt}\selectfont #1 } \par
    \vskip12pt
    { \fontsize{12pt}{14pt}\bfseries\selectfont\casprelimstitle } \par
    \vskip6pt
    \ifnum\theblind>0\relax
      \vspace*{\the\baselineskip}
    \else
      \seq_use:Nn \g_stm_prelimsau_seq { ,~ }
    \fi
    \vskip12pt
    \par
  }
  { }
\ExplSyntaxOff
\begin{document}
%% cas-dc sets the float-page fractions to 0.95, so a large float that does not fill 95 % of a page
%% is deferred to the end of the document; use the LaTeX defaults instead.
\renewcommand{\floatpagefraction}{0.5}
\renewcommand{\dblfloatpagefraction}{0.5}

\let\WriteBookmarks\relax
\def\floatpagepagefraction{1}
\def\textpagefraction{.001}

\shorttitle{QCAForge: an open, validated framework for binary and multi-valued QCA}
\shortauthors{M.~Janež et~al.}

\title[mode = title]{QCAForge: An open, validated framework for the design, simulation and robustness analysis of binary and multi-valued quantum-dot cellular automata}

\author[1]{Miha Janež}
[orcid=0000-0002-6096-3023]
\credit{Conceptualization, Methodology, Software, Validation, Investigation, Writing -- original draft}

\author[1]{Miha Krajnc}
[orcid=0009-0007-4842-5445]
\credit{Conceptualization, Methodology, Software, Validation, Investigation, Writing -- original draft}

\author[1]{Miha Mraz}
[orcid=0000-0002-7270-0714]
\credit{Conceptualization, Supervision, Writing -- review \& editing}

\author[1]{{Iztok} {Lebar Bajec}}
[orcid=0000-0003-4722-6712]
\cormark[1]
\ead{ilb@fri.uni-lj.si}
\credit{Conceptualization, Supervision, Writing -- review \& editing}

\affiliation[1]{organization={University of Ljubljana, Faculty of Computer and Information Science},
            addressline={Ve\v{c}na pot 113},
            city={Ljubljana},
            postcode={1000},
            country={Slovenia}}

\cortext[1]{Corresponding author}

\begin{abstract}
Research on quantum-dot cellular automata (QCA) relies on fragmented simulation tools: engines, cell layouts and file formats are rarely interoperable, multi-valued QCA is supported only by special-purpose simulators, and the engines are seldom validated against each other. We present QCAForge, an open, modular framework for the design, simulation and analysis of QCA with binary, ternary and quaternary logic, comprising a Rust simulation core, a command-line tool and a cross-platform desktop application. Designs and self-contained results are stored in two open formats, and QCADesigner designs are imported and exported. Three models share one interface: an intercellular Hartree approximation (ICHA) and QCADesigner's bistable and coherence-vector models, which we generalize from two-state to multi-modal eight-dot cells. On the 19 benchmark circuits of QCADesigner-E, the bistable and coherence-vector models reproduce all 143 decoded outputs of QCADesigner, the coherence-vector simulations run 2.1 to 3.2 times faster, and the dissipated energies agree with QCADesigner-E's within 1\,\% on 18 circuits. On elementary ternary structures, both generalized models reproduce the ICHA truth tables. On nine layouts of up to 7,872 cells generated with the design-automation framework fiction, QCAForge reproduces every logic function, whereas QCADesigner's bistable engine fails on six because of a convergence error. Exact two-cell calculations confirm the ICHA model for fully polarized drivers. Design checks and convergence reports accompany every simulation, and a robustness engine sweeps any parameter or random fabrication defects, scores every variant and runs unchanged on a workstation and as checkpointed Slurm job arrays. On a cluster, 16,000 simulations took 30 core-hours.
\end{abstract}

%% cas-dc places the keyword box in a zero-width \hbox without \hss, which triggers a
%% spurious 124pt overfull-box warning; give the box zero width (the layout is unchanged).
\ExplSyntaxOn
\box_gset_wd:Nn \g_stm_key_box { \c_zero_dim }
\ExplSyntaxOff

\maketitle

%% ===========================================================================
\section{Introduction}
\label{sec:introduction}

For decades, progress in digital technologies has relied on the persistent miniaturization of semiconductor devices. Classical CMOS technology, however, is approaching the physical and economic limits of further scaling, which motivates the search for alternative computing paradigms. Quantum-dot cellular automata (QCA) represent one of the most promising directions: instead of transporting charge through transistors, computation is based on the polarization of quantum cells and their mutual electrostatic interaction \citep{qcafirst,qcaClock}. This approach promises high integration density of logic primitives, low power dissipation and fast switching, positioning QCA as a potential successor to CMOS technology. Beyond binary operation, QCA cells with extended dot arrangements naturally support ternary (three-valued) logic, which further increases information density per cell \citep{Pecar_2008,Pecar_2008_adiabatic}.

Despite these prospects, QCA research remains a comparatively young and markedly fragmented field. Individual research groups develop their own simulation engines, data representations and tools, which are rarely interoperable. Models of different fidelity are in use, ranging from abstract logic-level approximations to detailed quantum-mechanical simulations, and different cell layouts and topologies are studied, which makes published results difficult to compare. Freely available tools, such as the widely used QCADesigner \citep{qcadesigner} or the ternary-oriented TQCAsim \citep{tqcasim}, are typically limited in functionality, tied to a single simulation model, or no longer actively maintained.

The absence of established standards manifests itself in inconsistent data representations of cells, layouts and architectures, incomparable simulation settings and ad-hoc file formats. The consequences are reduced reproducibility of experiments, cumbersome exchange of designs and scenarios between researchers, high entry costs for newcomers, and limited possibilities for the systematic evaluation of models and structures. What is missing is a modern, modular and extensible framework that integrates the design, simulation and analysis of QCA structures behind a stable, well-documented interface.

This paper addresses this gap. We present QCAForge, an open framework for the design, simulation and analysis of QCA whose central goals are to improve the reproducibility and comparability of experiments, to simplify the exchange of designs among researchers and tools, and to accelerate methodological development through multi-model support within a single, formally specified environment. The contributions of the paper are the following:

\begin{itemize}
    \item \textbf{Formal specification and logic modality.} We introduce a data model for cells, placement layers, signal generators and simulation models, and define open file formats for QCA designs (QCD) and self-contained simulation results (QCS). A selectable \emph{logic modality} interprets the same eight-dot cell as binary, ternary or quaternary logic, so that multi-valued designs are enumerated, labeled and scored consistently.
    \item \textbf{Software framework with interchangeable models for multi-modal cells.} We provide a reference implementation with three components: the simulation core QCACore, the command-line tool QCASim for scripted and large-scale use, and the desktop application QCAForge for interactive design, simulation and visual analysis on Windows and Linux. A bistable approximation, a time-dependent coherence-vector model and a quantum-mechanical intercellular Hartree approximation (ICHA) share one model interface. The bistable and coherence-vector models, the two engines of QCADesigner, have so far been formulated only for two-state cells. We generalize both, to our knowledge for the first time, to multi-modal cells with several polarization components, the bistable model through component-resolved kink energies and the coherence-vector model through the equivalent density-matrix equation, so that multi-valued designs can be simulated with fast approximate and time-dependent models as well as with the ICHA model. A design check before and a convergence report after every simulation guard against results that rest on faulty layouts or unconverged iterations.
    \item \textbf{Interoperability and validation.} QCADesigner designs are imported and exported, and a reproducible validation harness runs QCADesigner headlessly on the same circuits and input sequences. On the 19 benchmark circuits of QCADesigner-E, the bistable and coherence-vector models of QCAForge reproduce every decoded output of the corresponding QCADesigner engines. The remaining differences of the ICHA model are traced to the range of the interaction and, in one circuit, to the cell update order. The generalized bistable and coherence-vector models reproduce the truth tables of the ICHA model on elementary ternary structures. On layouts of up to $7{,}872$ cells generated by fiction, QCAForge reproduces every logic function, and the comparison reveals an error in QCADesigner's bistable convergence test that falsifies up to $56\,\%$ of its outputs. Exact two-cell calculations confirm the ICHA model, also for eight-dot cells, when the cells are driven by fully polarized neighbors.
    \item \textbf{Robustness analysis at scale.} Every numeric design and simulation parameter is exported under a stable identifier, and a built-in robustness engine sweeps these parameters or random fabrication defects (Monte Carlo), simulates all variants in parallel and scores their logical correctness, on a workstation or, split into checkpointed Slurm job arrays, on an HPC cluster, with bit-identical results. We evaluate the runtime against QCADesigner and the scaling on a production cluster.
\end{itemize}

Beyond its application domain, the framework addresses problems shared by engineering simulation software in general: a layered architecture that separates a numerical core from scripted and interactive front ends, open and versioned data formats that keep designs, settings and results together, deterministic parallel parameter sweeps that run unchanged on a workstation and on a distributed high-performance computing (HPC) cluster, and the systematic assessment of design reliability under manufacturing variations and defects. The design decisions and their evaluation are therefore also relevant to developers of computer-aided design and simulation tools for other emerging technologies.

The remainder of the paper is organized as follows. Section~\ref{sec:related} reviews related work. Section~\ref{sec:background} summarizes the background of QCA, including cell architectures, elementary structures, clocking and the three simulation models. Section~\ref{sec:framework} describes the architecture and implementation of the framework, the logic modality, the open file formats and the interoperability with QCADesigner. Section~\ref{sec:validation} reports the validation against QCADesigner on benchmark and fiction-generated layouts, the energy estimates, the consistency of the models on ternary structures and an exact reference for the ICHA model, and Section~\ref{sec:usecase} illustrates the robustness analysis on a benchmark circuit. Section~\ref{sec:performance} evaluates the runtime and the scaling to HPC clusters. Section~\ref{sec:limitations} discusses limitations, and Section~\ref{sec:conclusion} concludes the paper.

%% ===========================================================================
\section{Related work}
\label{sec:related}

\paragraph{Cell-level QCA simulators.} QCADesigner \citep{qcadesigner} is the de facto standard tool for the layout and simulation of binary QCA. It combines a cell-level layout editor with a bistable approximation and a coherence-vector model, and most published QCA circuits have been verified with it. QCADesigner-E \citep{torres2018energy} extends it with an estimate of the energy dissipated during switching, and QCAPro \citep{srivastava2009power} estimates upper bounds of the power dissipation of QCA layouts. These tools target four-dot binary cells and the file format of QCADesigner. For ternary QCA, TQCAsim \citep{tqcasim} provides a design and simulation environment for eight-dot cells, and new ternary gates, arithmetic circuits and sequential elements continue to be proposed \citep{ternary_innovative,Ghadamgahi2022,fattahi2025ternary,marjeghal2025novel}. Such designs are, however, typically verified with a single tool and published as figures rather than as machine-readable layouts, which makes them difficult to reproduce and compare. For molecular QCA, SCERPA \citep{ardesi2020scerpa} evaluates the information propagation with a self-consistent electrostatic algorithm, and ToPoliNano and MagCAD support the design and simulation of molecular and magnetic field-coupled circuits \citep{garlando2020topolinano}.

\paragraph{Design automation for field-coupled nanocomputing.} At higher levels of abstraction, the fiction framework \citep{walter2019fiction} and the Munich Nanotech Toolkit built around it \citep{walter2024mnt} provide logic synthesis, exact and heuristic placement and routing of clocked gate-level layouts, formal verification and gate libraries for QCA and silicon dangling bond (SiDB) logic. MNT Bench \citep{hofmann2024mntbench} collects benchmark layouts, and MNT Designer \citep{hofmann2025designer} offers a graphical front end for the complete flow. Physical simulation in this ecosystem focuses on SiDB logic, for which SiQAD \citep{ng2020siqad} and the QuickSim and QuickExact engines \citep{drewniok2023quicksim,drewniok2024quickexact} are available. These tools exchange layouts in documented formats, such as the gate-level format of fiction and the SiQAD format, and interoperate with QCADesigner and ToPoliNano files, but they work with binary gate libraries and do not simulate the cell-level physics of ternary QCA. The present framework is complementary: it targets the cell level, couples several physical models behind one interface and treats binary and ternary cells alike.

\paragraph{Robustness and fault tolerance.} The fabrication defects of QCA (displaced, misaligned, missing and additional cells) were classified early on \citep{tahoori2004defects}, and many later studies assess the defect tolerance of individual gates by simulating hand-modified layouts in QCADesigner \citep[e.g.,][]{zhang2015defect}. For ternary QCA, fault-tolerant designs have been proposed only recently \citep{marjeghal2025novel}. In SiDB logic, the related concept of an \emph{operational domain}, i.e., the region of a physical parameter space in which a gate implements its function, is computed automatically by grid search, flood fill or contour tracing \citep{walter2023opdomain} and explored interactively with the Operational Domain Explorer \citep{walter2025opdomexplorer}. The robustness analysis of the present framework brings this kind of systematic, automated study to cell-level QCA: any exported geometry, model or clock parameter can be swept, every variant is simulated with a physical model and scored against the expected logic function, and large studies can be distributed over an HPC cluster.

\paragraph{Comparison.} Table~\ref{tab:related} summarizes how QCAForge and QCASim relate to these tools. Like QCADesigner and TQCAsim, the framework works at the cell level, but it is not tied to one cell type or one physical model: the ICHA model handles any number of dots and electrons per cell, the bistable and coherence-vector models are generalized to multi-modal cells, binary and ternary layers can be combined in one design, the logic modality selects binary, ternary or quaternary interpretation, and further models are added through a common interface and then appear in all front ends. Whereas the other cell-level tools are interactive desktop applications, the same QCACore engine runs in the desktop application, the command-line tool, the Python scripts and Slurm job arrays, so an experiment prepared interactively can be repeated unattended and at scale with identical results. The open QCD and QCS formats store a design together with its complete simulation configuration, and the results together with their provenance, which goes beyond the layout exchange formats of QCADesigner, fiction and SiQAD. Finally, the robustness analysis generalizes the idea of operational domains, so far automated for SiDB gates, to arbitrary geometry, model and clock parameters of cell-level QCA designs. On the other hand, the framework provides neither logic synthesis nor automatic placement and routing, for which fiction is the established tool. Its energy-dissipation estimates follow QCADesigner-E and reproduce its results (Section~\ref{sec:val-energy}). QCADesigner designs can, moreover, be imported and exported (Section~\ref{sec:qca-interop}), so that layouts drawn in QCADesigner or exported by fiction can be simulated with all models of the framework and compared with QCADesigner's own results (Section~\ref{sec:validation}). Reading fiction's gate-level format directly is left for future work.

\begin{table*}
\centering
\caption{Comparison of QCAForge and QCASim with related design and simulation tools for field-coupled nanocomputing, according to their publications and documentation (---: not provided as a built-in feature, to our knowledge; n/s: not specified in the publication).}
\label{tab:related}
\footnotesize
\setlength{\tabcolsep}{3pt}
\renewcommand{\arraystretch}{1.15}
\begin{tabular}{@{}>{\raggedright}p{2.3cm} >{\raggedright}p{1.4cm} >{\raggedright}p{2.1cm} >{\raggedright}p{2.8cm} >{\raggedright}p{2.6cm} >{\raggedright}p{1.9cm} >{\raggedright\arraybackslash}p{2.7cm}@{}}
\toprule
Tool & Level & Cells / technology & Physical models & Front ends & File formats & Parameter sweeps \\
\midrule
QCADesigner \citep{qcadesigner} & Cell & Binary QCA (4 dots) & Bistable, coherence vector & GUI & QCADesigner & --- \\
QCADesigner-E \citep{torres2018energy} & Cell & Binary QCA (4 dots) & Coherence vector with energy dissipation & GUI & QCADesigner & --- \\
TQCAsim \citep{tqcasim} & Cell & Ternary QCA & Ternary cell model with energy calculation & GUI (Windows, Linux) & n/s & n/s \\
fiction / MNT \citep{walter2019fiction,walter2024mnt,hofmann2025designer} & Logic, gate & Gate libraries for QCA, iNML and SiDB & SiDB: QuickSim, QuickExact & CLI, C++ library, Python, GUI (MNT Designer) & fiction gate level, SiQAD; QCADesigner and ToPoliNano export & Operational domains of SiDB gates \\
SiQAD \citep{ng2020siqad} & Atomic & SiDB & Ground-state simulation (plug-ins) & GUI & SiQAD & --- \\
\addlinespace
QCAForge / QCASim (this work) & Cell & Any number of dots per cell; binary, ternary and quaternary logic & Bistable and coherence vector, both for multi-modal cells (the latter with energy dissipation), ICHA; common model interface & GUI, CLI, Rust library, Python scripts, Slurm job arrays & QCD (designs), QCS (results); QCADesigner import and export & Any exported geometry, model or clock parameter (one or two at a time) and Monte Carlo defects, multi-threaded and on HPC clusters \\
\bottomrule
\end{tabular}
\end{table*}

%% ===========================================================================
\section{Background}
\label{sec:background}

Quantum-dot cellular automata were conceived as a quantum analogue of classical cellular automata. Their realization with quantum dots was introduced by Lent and Tougaw in 1994 as an alternative to CMOS technology \citep{qcafirst}. A QCA structure is an arrangement of cells in space. The state of each cell depends on the states of its neighbors, and information propagates through the structure by means of electrostatic interaction alone.

\subsection{QCA cells and stable states}
\label{sec:cells}

\begin{figure}
    \centering
    \includegraphics{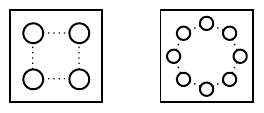}
    \caption{Schematic of a binary QCA cell with four quantum dots (left) and a ternary QCA cell with eight quantum dots (right).}
    \label{fig:qca-cells}
\end{figure}

The QCA cell is the elementary building block of a QCA structure. It is a planar structure, typically only a few nanometers in size, composed of semiconductor quantum dots that confine charged particles. A quantum dot localizes charge by trapping an electron with potential barriers. Neighboring dots (intra-cell) are connected by tunneling junctions through which the trapped electrons can move. Figure~\ref{fig:qca-cells} shows a binary (two-state) cell with four quantum dots and a ternary cell with eight quantum dots arranged on a circle.

Quantum tunneling between adjacent dots is what allows the electrons to actually redistribute among them, while their distribution within a cell arises from minimization of the total electrostatic potential energy. The electrostatic force $\mathbf{F}$ between two charges $q_1$ and $q_2$ located at $\mathbf{r}_1$ and $\mathbf{r}_2$ is
\begin{equation}
    \mathbf{F} = \frac{q_1 q_2}{4 \pi \epsilon_0} \, \frac{\mathbf{r}_1 - \mathbf{r}_2}{|\mathbf{r}_1 - \mathbf{r}_2|^3},
    \label{eq:coulomb}
\end{equation}
where $\epsilon_0$ is the vacuum permittivity. Within an isolated cell, the electrons therefore settle in those quantum dots in which their mutual distance is maximized, i.e., in the configuration of minimal energy, while the net charge of the cell remains zero.

\begin{figure}
    \centering
    \includegraphics{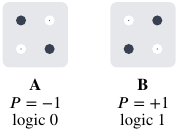}
    \caption{The two stable states of a binary QCA cell, drawn as in QCAForge.}
    \label{fig:qcacell-stable}
\end{figure}

\begin{figure}
    \centering
    \includegraphics{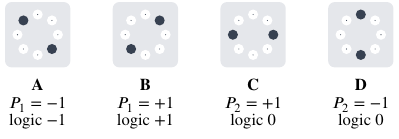}
    \caption{The four stable states of a ternary QCA cell, their polarization components according to Eq.~(\ref{eq:ternary-polarization}) and their mapping to the three logic values, drawn as in QCAForge.}
    \label{fig:qcacellternary-stable}
\end{figure}

A placement of the electrons that minimizes the energy is called a \emph{stable state} of the cell. The number of stable states depends on the number of quantum dots and electrons. A binary cell with four dots and two electrons has two stable states, which the framework denotes A and B. The polarization $P$ is defined as the normalized charge difference between the two diagonals, state A ($P=-1$) represents logic $0$ and state B ($P=+1$) logic $1$ (Fig.~\ref{fig:qcacell-stable}). The eight-dot ternary cell admits four energetically stable configurations, denoted A--D in Fig.~\ref{fig:qcacellternary-stable}. Its state is described by two polarization components,
\begin{equation}
    P_1 = \frac{\rho_1 + \rho_5 - \rho_3 - \rho_7}{\sum_i \rho_i}, \qquad
    P_2 = \frac{\rho_0 + \rho_4 - \rho_2 - \rho_6}{\sum_i \rho_i},
    \label{eq:ternary-polarization}
\end{equation}
where $\rho_i$ is the charge in dot $i$ and the dots are numbered counter-clockwise from the positive $x$ axis. Following the balanced-ternary convention of the TQCA literature, state A ($P_1=-1$, electrons on the upper-left/lower-right diagonal) represents logic $-1$, state B ($P_1=+1$, the other diagonal) logic $+1$, and the two degenerate states with the electrons aligned horizontally (C, $P_2=+1$) or vertically (D, $P_2=-1$) both represent logic $0$. The framework can also interpret the eight-dot cell as quaternary logic, in which C and D are distinct values (Section~\ref{sec:modality}).

\subsection{Elementary structures}
\label{sec:elementary}

Inter-cell interaction is likewise governed by Coulomb's law: a cell whose energy balance is perturbed by its neighbors relaxes into the stable state most compatible with the neighborhood. Exploiting this dynamic enables the construction of the elementary logic structures from which computing machines are assembled.

\begin{figure}
    \centering
    \includegraphics[width=0.7\columnwidth]{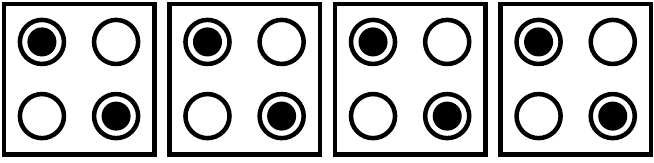}
    \caption{A wire of binary QCA cells propagating logic $0$.}
    \label{fig:qca-wire}
\end{figure}

\paragraph{Wire.} A wire transfers the polarization state across a sequence of cells (Fig.~\ref{fig:qca-wire}) and may be routed horizontally or vertically. For binary QCA, a special variant is built from cells rotated by $45^\circ$, in which the polarization alternates from cell to cell: alternate cells carry the original polarization and the intervening cells the inverted one. A major advantage of binary QCA structures is the loss-free coplanar crossing of wires, since rotated-cell wires do not disturb wires built from standard cells \citep{gin1999altgeometry,devadoss2009coplanar}. For ternary QCA, the specific eight-dot cell topology precludes coplanar crossing, so dedicated two-layer, clock-synchronized crossings must be used instead \citep{lebarbajec2012crossings}. 

\paragraph{Inverter.} Displacing a cell perpendicularly with respect to the wire direction stabilizes its polarization at the opposite value, which is the simplest QCA structure that realizes logic negation.

\paragraph{Majority gate.} The majority gate consists of three input cells, one internal cell and one output cell, and computes
\begin{equation}
    f(x_1, x_2, x_3) = x_1 x_2 \lor x_2 x_3 \lor x_1 x_3 ,
    \label{eq:qca-majority}
\end{equation}
where $x_1$, $x_2$ and $x_3$ are the input logic states. Fixing one input to logic $1$ yields a disjunction and fixing it to the lowest logic state ($0$ in binary and $-1$ in ternary) a conjunction, so the majority gate serves as the universal combinational primitive of QCA design.

\subsection{Clocking}
\label{sec:clocking}

As in CMOS circuits, larger QCA structures require a synchronization mechanism that directs the flow of polarization between cells, enforces unidirectional signal propagation so that a cell is not driven by conflicting, not-yet-latched neighbor states, and, through adiabatic switching, avoids the formation of metastable states \citep{qcaClock,hennessy2001clocking}. Synchronization is realized by raising and lowering the inter-dot potential barriers within each cell. The barrier state is described by the tunneling energy $\gamma$, which is proportional to the probability of electron tunneling between dots, so that high barriers correspond to low $\gamma$ and low barriers to high $\gamma$. The clock is delivered to the cells indirectly, as an electric field acting over a larger region. The clock period is divided into four phases: \emph{switch} (barriers rise from low to high, and the cell settles into the minimal-energy state consistent with its neighbors), \emph{hold} (barriers remain high/closed, and the cell acts as a fixed driver for its neighbors), \emph{release} (barriers fall again, allowing the cell to change state) and \emph{relax} (barriers remain low/open, and the cell is neutral). Neighboring pipeline stages of a structure are assigned successive clock phase offsets so that computed states are latched and propagated in an orderly fashion.

The clock generator of the framework offers three waveforms for the tunneling energy of the four clock zones. In its own waveform, each of the four phases lasts a quarter of the period, and the switch and release phases are raised-cosine ramps. The waveform of QCADesigner \citep{qcadesigner} is a cosine with twice the amplitude range, clipped to the minimum and maximum energy, so that a zone holds for about $40\,\%$ of the period and switches within about $8\,\%$ of it. It is used to reproduce QCADesigner's simulations (Section~\ref{sec:validation}). The third, available for the coherence-vector model, is the Gaussian clock of QCADesigner-E \citep{torres2018energy}, whose rising and falling flanks last a quarter of the period each. It is used to reproduce QCADesigner-E's energy estimates (Section~\ref{sec:val-energy}).

\subsection{Simulation models}
\label{sec:models}

Several methods exist for simulating QCA, differing in computational cost and fidelity. The framework presented here ships with three built-in models (described in the following sections). Further models can be added by implementing a common model interface (Section~\ref{sec:architecture}). A simulation advances in discrete time steps called \emph{samples}. For every sample the clock generator supplies the values of the four clock phases and the input generator supplies the states of the input cells. The model then determines the states of all other cells \emph{iteratively}: in each iteration every cell is recomputed from the current states of its neighbors, and the iterations are repeated until no cell changes by more than a convergence tolerance or until a maximum number of iterations per sample is reached. Only the converged states are recorded, once per sample. The time-dependent coherence-vector model (Section~\ref{sec:coherence}) is the exception: it integrates the equation of motion of all cells over the physical duration of a sample in \texttt{pre\_cal\-cu\-late}, and a single iteration completes the sample. Accordingly, every simulation model implements three functions: \texttt{initiate}, invoked once before the simulation with the full list of cells, where memory can be reserved and invariants precomputed; \texttt{pre\_cal\-cu\-late}, invoked at the beginning of every iteration with the clock-phase values and input states of the current sample, and \texttt{calculate}, which computes the new state of a given cell within an iteration and reports whether the state has converged. Within an iteration, the cells are processed sequentially in the order in which they are stored in the design. By default, the bistable model updates them synchronously (Jacobi-style): \texttt{calculate} reads the neighbors' states from the previous iteration and writes the new state to a separate buffer, so the result of an iteration does not depend on the processing order. The ICHA model updates the cells in place by default (Gauss--Seidel-style), using the states already computed in the current iteration, which typically accelerates convergence. The iterations of a sample continue until no cell changes by more than the convergence tolerance, so the converged state is a self-consistent fixed point. Both models offer the update order as a model setting: sequential in the stored order (the default of the ICHA model), reverse, a reproducible random order that is reshuffled in every iteration, or simultaneous (Jacobi-style, the default of the bistable model; in the ICHA model with linear mixing of the old and new states), which is independent of any order and makes the cell updates of an iteration mutually independent. In addition, a model describes its own configurable parameters (model settings and clock-generator settings) as a typed option list with names, descriptions, units and admissible ranges, from which the desktop application builds its settings dialogs and the parameter export of Section~\ref{sec:parameter-export} is derived.

\subsubsection{Bistable approximation}
\label{sec:bistable}

The bistable model, adopted from QCADesigner \citep{qcadesigner}, approximates the nonlinear inter-cell response function and is valued primarily for its speed, enabling rapid functional verification of binary QCA layouts. Because the model yields only the converged state of each sample and abstracts away switching transients, it cannot capture the dynamics between consecutive samples and is not suited to genuinely dynamic simulations. For a two-state (four-dot) cell, the polarization $P_i$ of cell $i$ is obtained from the inter-cell response relation
\begin{equation}
    P_i = \frac{\dfrac{1}{2 \gamma_i} \sum_j E^k_{i,j} P_j}{\sqrt{1 + \left( \dfrac{1}{2 \gamma_i} \sum_j E^k_{i,j} P_j \right)^2}},
    \label{eq:bistable-p}
\end{equation}
where $P_j$ are the polarizations of the neighboring cells, $\gamma_i$ is the tunneling energy implementing the clock and $E^k_{i,j}$ is the kink energy between cells $i$ and $j$,
\begin{equation}
    E^k_{i,j} = E^{\mathrm{opp}}_{i,j} - E^{\mathrm{same}}_{i,j}, \qquad
    E_{i,j} = \frac{1}{4 \pi \epsilon_0 \epsilon_r} \sum_{a \in i} \sum_{b \in j} \frac{q_a q_b}{|\mathbf{r}_a - \mathbf{r}_b|},
    \label{eq:kink-energy}
\end{equation}
i.e., the difference between the electrostatic energies of the two cells with opposite and with equal polarizations, where $q_a = \pm e_0/2$ are the dot charges of the respective polarization states relative to the neutral background, $\mathbf{r}_a$ the dot positions and $\epsilon_r$ the relative permittivity of the medium, as defined in QCADesigner. The kink energies are precomputed for all neighbor pairs, with the neighborhood radius adjustable by the user.

In its original form, the approximation reduces every cell to a two-level system and is therefore restricted to binary cells. QCADesigner applies it only to four-dot cells. QCACore generalizes it to multi-modal cells, i.e., cells with several polarization components, such as the eight-dot cell, whose stable states encode binary, ternary or quaternary values (Section~\ref{sec:modality}). The polarization is treated as a vector with the two components $P_1$ and $P_2$ of Eq.~(\ref{eq:ternary-polarization}), and a kink energy is computed from the actual dot geometry for every pair of components of two neighboring cells. The kink energies between equal components are normalized to a common magnitude, so that no component outweighs another merely because of its dot geometry. Each cell then commits to the component with the strongest net field: that component takes the sign of its field and the magnitude given by Eq.~(\ref{eq:bistable-p}) for the sum of the field magnitudes of all components, and the other component is set to zero. This generalization is heuristic: it is not derived from a multi-level cell Hamiltonian and, in particular, neglects tunneling between the four stable configurations A--D. It nevertheless reproduces the truth tables of the ICHA model on all elementary ternary structures (Section~\ref{sec:cross-model}) at a small fraction of its cost, which makes it suited to fast functional checks of multi-valued layouts. The coherence-vector model (Section~\ref{sec:coherence}) and the ICHA model (Section~\ref{sec:icha}), which are derived from a cell Hamiltonian, additionally follow the switching dynamics and resolve the charge distribution within the cell, respectively. Cells with other numbers of dots are not supported by the bistable model.

\subsubsection{Coherence-vector model}
\label{sec:coherence}

The coherence-vector model, the second engine of QCADesigner \citep{qcadesigner}, follows the time evolution of the cells and therefore captures switching transients and the finite speed of the clock, which the bistable model abstracts away \citep{tougaw1996dynamic,timler2002power}. Each four-dot cell is treated as a two-state quantum system that interacts with its neighbors in a mean-field (Hartree) approximation. In the basis of its two polarization states, the Hamiltonian of cell $i$ is
\begin{equation}
    H_i = -\gamma_i\,\sigma_x - \frac{1}{2}\Bigl(\sum_j E^k_{i,j} P_j\Bigr)\sigma_z ,
    \label{eq:cv-hamiltonian}
\end{equation}
where $\sigma_x$ and $\sigma_z$ are Pauli matrices, and its state is the coherence vector $\boldsymbol{\lambda}_i = (\langle\sigma_x\rangle, \langle\sigma_y\rangle, \langle\sigma_z\rangle)$, whose $z$ component is the polarization $P_i$. The vector precesses about the energy vector $\boldsymbol{\Omega}_i$ and relaxes, with the relaxation time $\tau$, towards the thermal equilibrium $\boldsymbol{\lambda}^{\mathrm{ss}}_i$ of the instantaneous Hamiltonian at temperature $T$:
\begin{equation}
\begin{gathered}
    \frac{\mathrm{d}\boldsymbol{\lambda}_i}{\mathrm{d}t} = \boldsymbol{\Omega}_i \times \boldsymbol{\lambda}_i - \frac{\boldsymbol{\lambda}_i - \boldsymbol{\lambda}^{\mathrm{ss}}_i}{\tau}, \\
    \boldsymbol{\Omega}_i = \frac{1}{\hbar}\Bigl(-2\gamma_i,\ 0,\ -\sum_j E^k_{i,j} P_j\Bigr), \\
    \boldsymbol{\lambda}^{\mathrm{ss}}_i = -\frac{\boldsymbol{\Omega}_i}{|\boldsymbol{\Omega}_i|} \tanh\frac{\hbar |\boldsymbol{\Omega}_i|}{2 k_B T} .
\end{gathered}
\label{eq:cv-motion}
\end{equation}
The equation is integrated with a fixed time step, by the explicit Euler method (as in QCADesigner) or by the classical fourth-order Runge--Kutta method. In every time step all cells advance from the polarizations of the previous step, so the result does not depend on the order of the cells. The physical duration of a clock period is a clock-generator setting. The samples of a simulation are spread evenly over it, and the clock energies are interpolated linearly between consecutive samples. Before the first time step, the steady state of all cells is computed self-consistently, as in QCADesigner. Neighbors are taken strictly within the radius of effect, which matters on regular grids, where the default radius of QCADesigner (80\,nm) coincides with the distance to the fourth cell of a straight wire on its 20\,nm grid.

Equations~(\ref{eq:cv-hamiltonian}) and~(\ref{eq:cv-motion}) describe two-state cells, to which QCADesigner and QCADesigner-E restrict the model. QCACore generalizes it to multi-modal cells: for a cell with several polarization components (e.g., the eight-dot cell), the model integrates the equivalent equation for the density matrix $\rho_i$ in the basis of the states $\pm1$ of every component,
\begin{equation}
\begin{gathered}
    \frac{\mathrm{d}\rho_i}{\mathrm{d}t} = -\frac{\mathrm{i}}{\hbar}\,[H_i, \rho_i] - \frac{\rho_i - \rho^{\mathrm{ss}}_i}{\tau}, \\
    \rho^{\mathrm{ss}}_i = \frac{\exp(-H_i / k_B T)}{\operatorname{Tr} \exp(-H_i / k_B T)}, \\
    (H_i)_{s s'} = -\frac{1}{2}\,\delta_{s s'} \sum_m s_m \sum_j \sum_n E^k_{i,j,mn}\, P_{j,n} \;-\; \gamma_i\,(1 - \delta_{s s'}) ,
\end{gathered}
\label{eq:cv-density}
\end{equation}
where $s$ runs over the basis states, $s_m \in \{-1, 0, +1\}$ is the value of component $m$ in state $s$, $P_{j,n}$ is component $n$ of the polarization of neighbor $j$, $E^k_{i,j,mn}$ are the component-resolved kink energies of the bistable model (Section~\ref{sec:bistable}) and the clock couples every pair of basis states. The polarization of component $m$ is the occupation of its state $+1$ minus that of its state $-1$. For a two-state cell, Eq.~(\ref{eq:cv-density}) is identical to Eq.~(\ref{eq:cv-motion}), which the test suite verifies numerically for both integration methods. The default settings of the model are those of QCADesigner (temperature $1\,\mathrm{K}$, relaxation time $1\,\mathrm{fs}$, time step $0.1\,\mathrm{fs}$, tunneling energies of $3.8\times10^{-23}$ and $9.8\times10^{-22}\,\mathrm{J}$ in the hold and relax phases), which suit cells of about $20\,\mathrm{nm}$. The kink energies of the larger eight-dot cells considered in Section~\ref{sec:cross-model} are much smaller, and these cells are simulated with a hold energy and a temperature close to zero.

The model also follows the energy of every cell, $E_i = \langle H_i\rangle = \operatorname{Tr}(H_i\rho_i)$, which for a two-state cell is $-\gamma_i\lambda_{i,x} - \frac{1}{2}\bigl(\sum_j E^k_{i,j}P_j\bigr)\lambda_{i,z}$. Its rate of change consists of the explicit time dependence of the Hamiltonian, through the clock and the neighbors, and of the relaxation, since the precession conserves $\langle H_i\rangle$. The energy that leaves the cell per unit time therefore splits into three flows \citep{timler2002power,torres2018energy},
\begin{equation}
\begin{gathered}
    p^{\mathrm{bath}}_i = \frac{E_i - E^{\mathrm{ss}}_i}{\tau}, \qquad
    p^{\mathrm{clk}}_i = \lambda_{i,x}\,\frac{\mathrm{d}\gamma_i}{\mathrm{d}t}, \\
    p^{\mathrm{nb}}_i = \frac{\lambda_{i,z}}{2}\,\frac{\mathrm{d}}{\mathrm{d}t}\Bigl(\sum_j E^k_{i,j}P_j\Bigr), \\
    p^{\mathrm{bath}}_i + p^{\mathrm{clk}}_i + p^{\mathrm{nb}}_i = -\frac{\mathrm{d}E_i}{\mathrm{d}t},
\end{gathered}
\label{eq:cv-energy}
\end{equation}
the power dissipated to the thermal bath, with $E^{\mathrm{ss}}_i = \operatorname{Tr}(H_i\rho^{\mathrm{ss}}_i)$ the energy of the instantaneous equilibrium, and the power given to the clock and to the neighbors (negative when taken from them). For several components, $\lambda_{i,x}$ is replaced by the sum of the off-diagonal elements of $\rho_i$ and the neighbor term is summed over the components. QCAForge integrates the three flows over every time step from the state at its start, so that with Euler integration they add up exactly to the decrease of $E_i$, and sums them per clock cycle of every cell, which begins when the clock of the next zone rises through the middle of its range, as in QCADesigner-E. Over a cycle that returns a cell to its initial state, the flows sum to zero: the work done on the cell by the clock and its neighbors is dissipated to the bath.

\subsubsection{Quantum-mechanical (ICHA) model}
\label{sec:icha}

The quantum-mechanical model, based on the intercellular Hartree approximation (ICHA), provides the best approximation of QCA behavior available in the framework, since it also captures quantum effects. Its general formulation is a further advantage: it can be instantiated for an arbitrary number of quantum dots and confined electrons per cell, at the price of a numerical cost that grows with the number of cells and dots. The dynamics of a cell is governed by the Hamiltonian
\begin{equation}
    H^c = H^c_0 + H^c_{\mathrm{int}} ,
    \label{eq:hamilton-all}
\end{equation}
where $H^c_0$ describes the isolated cell and $H^c_{\mathrm{int}}$ its interaction with the environment.

The isolated cell is described by a Hubbard-type Hamiltonian that respects Coulomb's law \citep{hamilton_model},
\begin{multline}
    H^c_0 =
    \sum_{i,\sigma} E_0\, \hat{n}_{i,\sigma}
    + \sum_{i>j,\sigma} t_{i,j} \left( \hat{a}_{i,\sigma}^\dag \hat{a}_{j,\sigma} + \hat{a}_{j,\sigma}^\dag \hat{a}_{i,\sigma}\right)
    \\
    + \sum_{i} E_Q\, \hat{n}_{i,\uparrow} \hat{n}_{i,\downarrow}
    + \sum_{i>j,\sigma,\sigma'} \frac{e_0^2}{4\pi \epsilon_0 \epsilon_r} \frac{\hat{n}_{i,\sigma} \hat{n}_{j,\sigma'}}{|\mathbf{r}_i - \mathbf{r}_j|} ,
    \label{eq:hamilton-cell}
\end{multline}
where the first term sums the on-site energies $E_0$ of an electron with spin $\sigma$ in dot $i$ ($\hat{n}_{i,\sigma}$ is the number operator), the second term models tunneling between dots $i$ and $j$ with tunneling energy $t_{i,j}$ ($\hat{a}^\dag$ and $\hat{a}$ are the creation and annihilation operators, a closed barrier corresponds to $t_{i,j}=0$), the third term accounts for the charging energy $E_Q$ of two electrons with opposite spins occupying the same dot,
\begin{equation}
    E_Q = \frac{e_0^2}{4\pi \epsilon_0 \epsilon_r} \cdot \frac{3}{D} ,
    \label{eq:eq-charging}
\end{equation}
with $D$ the dot diameter and $e_0$ the elementary charge, which QCACore models as the Coulomb energy of two electrons a third of the dot diameter apart, and the fourth term captures the Coulomb interaction between electrons in different dots of the cell.

The inter-cell dynamics is described by the perturbation component
\begin{equation}
    H^c_{\mathrm{int}} = \sum_{i\in c,\, \sigma} V_i^c\, \hat{n}_{i,\sigma} ,
    \label{eq:hamilton-inter}
\end{equation}
where the potential $V_i^c$ at dot $i$ of the observed cell $c$ is the superposition of contributions of all dots $j$ of all other cells $k$,
\begin{equation}
    V_i^c = \sum_{k \neq c} \sum_{j \in k} \frac{e_0^2}{4\pi \epsilon_0 \epsilon_r} \, \frac{\rho^k_j - \widetilde{\rho}}{|\mathbf{r}_{k,j} - \mathbf{r}_{c,i}|} ,
    \label{eq:hamilton-inter-sub}
\end{equation}
with $\rho^k_j$ the charge density in dot $j$ of cell $k$ and $\widetilde{\rho}$ the constant positive background charge per dot (number of electrons divided by the number of dots within a cell).

The ground state of a cell is obtained from the time-independent Schr\"odinger equation $\hat{H}^c |\Psi_i\rangle = E_i |\Psi_i\rangle$. The eigenstates are expanded over the basis $|\Phi_j\rangle$ of all possible electron arrangements in the cell, for the eight-dot, two-electron ternary cell this yields $8^2 = 64$ basis states. The Hamiltonian matrix elements $H_{i,j} = \langle \Phi_i | \hat{H}^c | \Phi_j \rangle$ are computed numerically, and the ground state $|\Psi_0\rangle = \sum_j \Psi^0_j |\Phi_j\rangle$ is obtained by diagonalization in this basis. The charge probability density in dot $i$ then follows as $\rho_i = \langle \Psi_0 | \sum_{\sigma} \hat{n}_{i,\sigma} | \Psi_0 \rangle$, from which the cell polarization and the corresponding logic value are derived.

Because the potential $V_i^c$ depends on the charge densities of the other cells, the states of all cells in a sample are found self-consistently: in every iteration the Hamiltonian of each cell is updated with the current clock value and the current densities of the other cells and diagonalized again, and the iterations stop when no dot density changes by more than the convergence tolerance or when the iteration limit is reached. By default the cells are updated one after another in the order in which they are stored in the design, and each cell already sees the densities that the preceding cells obtained in the same iteration (a Gauss--Seidel scheme). Other update orders are implemented as well and can be selected as a model setting (Section~\ref{sec:simulation}): the reverse order, a reproducible random order that is reshuffled in every iteration, and a simultaneous (Jacobi) update, in which every cell is computed from the densities of the previous iteration and the result is mixed with its previous density. Only the ground state of a cell is needed. Its Hamiltonian matrix is real, symmetric and sparse (the Coulomb energies on the diagonal and the tunneling between neighboring dots off it), so QCACore computes the lowest eigenpair with the Lanczos method \citep{golub2013matrix}, with full reorthogonalization and a fixed start vector: the Lanczos iteration stops when the residual norm of the eigenpair falls below $10^{-13}$ of the norm of the matrix, and the lowest eigenpair of the small tridiagonal matrix is found by bisection and inverse iteration. A unit test checks the result against a full diagonalization. The Lanczos iterations are nested within the self-consistency iterations and are distinct from them.

%% ===========================================================================
\section{The software framework}
\label{sec:framework}

The central engineering contribution of this work is a software framework that supports the design, simulation and analysis of QCA structures within a single, coherent environment.

\subsection{Architecture}
\label{sec:architecture}

\begin{figure*}
\centering
\includegraphics{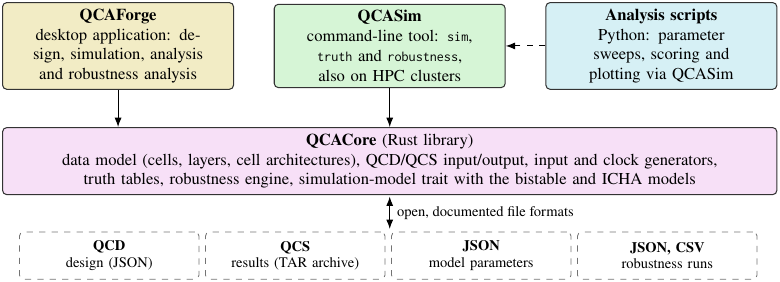}
\caption{Overall architecture of the framework. Both front ends use the QCACore library, which implements the data model, the open file formats and the simulation models. The robustness engine in QCACore is shared by both front ends, and the Python analysis scripts drive the command-line tool and use the same parameter identifiers.}
\label{fig:architecture}
\end{figure*}

The architecture is driven by the needs of the target users, who are researchers in the QCA field --- atypical, advanced users with three primary requirements: \emph{extensibility}, i.e., the ability to add or replace simulation models, analyses and other functionality; \emph{openness}, i.e., a clear, open programming interface that allows the framework to be embedded in other environments (e.g., MATLAB or Python pipelines); and \emph{reliability}, i.e., reproducible and deterministic simulation runs. These requirements led to a modular architecture with a strict separation of concerns and a clearly delimited system core. As shown in Fig.~\ref{fig:architecture}, the framework comprises three components:

\begin{enumerate}
    \item \textbf{Core (QCACore)}\footnote{Source code: \url{https://github.com/mihajanez/QCASim}}: a library containing the data types and algorithms for modeling structures and executing simulations, the file format implementations, and the input and clock signal generators;
    \item \textbf{Command-line tool (QCASim)}\footnotemark[1]: a CLI front end intended for headless use of the simulator, designed for scripted environments, for integration into reproducible research pipelines and for robustness studies on high-performance computing clusters;
    \item \textbf{Desktop application (QCAForge)}\footnote{Source code: \url{https://github.com/mihajanez/QCAForge}}: a graphical interface for the interactive design of structures, simulation configuration, result visualization and detailed analysis.
\end{enumerate}

Simulation models are integrated through a common Rust trait (Section~\ref{sec:models}) and registered in QCACore. Once registered, a model is available in both front ends on an equal footing with the built-in ones, including automatically generated settings dialogs, the parameter export and the robustness analysis, so that new modeling approaches can be evaluated without changes to the front ends. Loading models from separately compiled plug-in libraries at run time is planned as future work.

\subsection{Implementation technologies}
\label{sec:technology}

The implementation focuses on modern technologies that guarantee portability and easy access across platforms, with the user interface separated from the logic and the data layer.

The core is implemented in Rust \citep{rust}, which provides direct access to system resources and low-level operations, essential for fast and deterministic simulation, together with static typing and strict ownership semantics that yield robust memory management. The language standard ensures portability across operating systems and enables the direct embedding of the simulation core into both the CLI tool and the graphical front end. The CLI tool is likewise implemented in Rust and built with the standard Cargo package manager and build system \citep{cargo}. Core and CLI are developed as separate modules, with the CLI depending on the core library.

For the desktop application, classical native toolkits complicate porting across operating systems, whereas pure web applications lack efficient access to system resources. We therefore adopted Tauri \citep{tauri}, a modern alternative to Electron \citep{electron,chromium} that reuses the web engine already present on the host operating system, which markedly reduces the resource footprint and simplifies maintenance. The user interface inside the application is built with the Svelte framework \citep{svelte}, whose component-based, reactive model eases the development of dynamic, responsive interfaces.

\subsection{Application overview and workflow}
\label{sec:app-overview}

QCAForge is organized as a single-window application with a start page and three working views --- \emph{Design}, \emph{Analysis} and \emph{Robustness} --- between which the user switches through a narrow sidebar (Fig.~\ref{fig:gui-overview}). Each view keeps its state while another view is active, so a design can be edited, simulated, inspected and swept without reopening files. The start page lists recent designs and results and links to example circuits. A new design starts from a short wizard that chooses the simulation model and the cell architecture of the first layer, so that every design is simulatable from the start.

A typical session follows the research workflow of Fig.~\ref{fig:architecture}. (i)~A structure is drawn in the design view, or an existing QCD file is opened. (ii)~The simulation model, its constants, the clock generator and, optionally, an explicit input sequence are configured in dialogs that are generated automatically from the option list of the selected model (Section~\ref{sec:simulation}). (iii)~The design is checked and simulated in the background, with progress and cancellation, and the result is written to a QCS file. (iv)~The result is inspected in the analysis view (Section~\ref{sec:analysis-gui}). (v)~The robustness view sweeps any exported parameter and maps the correctness of all design variants (Section~\ref{sec:robustness-view}). Because every step reads and writes the open QCD and QCS formats, each of them can also be performed with the command-line tool or the Python scripts, and results can be exchanged freely between the three front ends.

\subsection{Interactive design}
\label{sec:designer}

\begin{figure*}
\centering
\includegraphics[width=\textwidth]{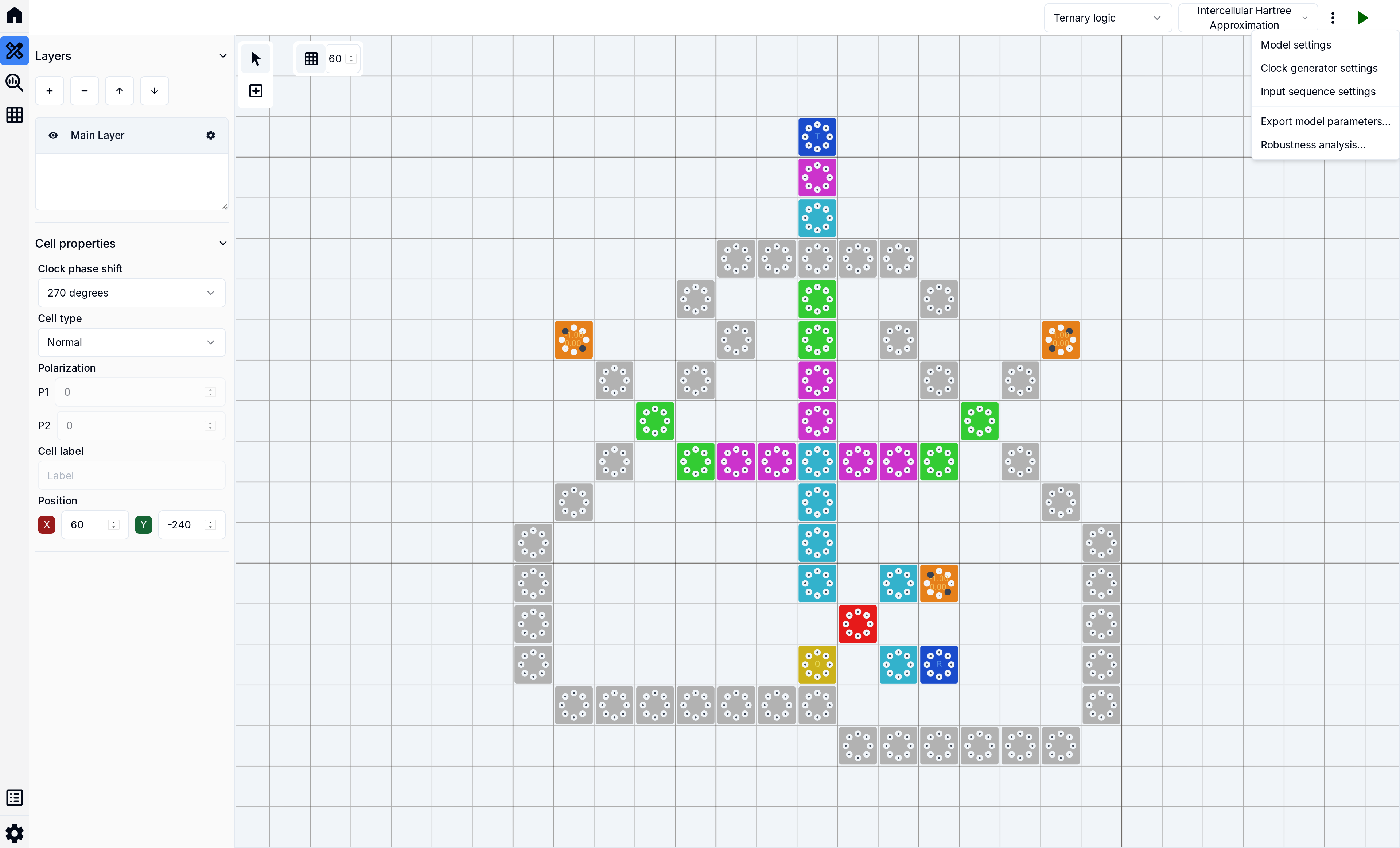}
\caption{Main window of QCAForge in the design view, with a ternary toggle flip-flop with reset loaded. The narrow sidebar on the left switches between the start page and the design, analysis and robustness views; the panels next to it hold the layer list and the properties of the selected cell (here the reset gate, highlighted in red); the tool bar above the canvas selects the selection or insertion tool and the grid spacing; and the controls at the top right select the logic modality and the simulation model, open the settings menu (shown open: model, clock generator and input sequence settings, parameter export and robustness analysis) and start the simulation.}
\label{fig:gui-overview}
\label{fig:qcadesign}
\end{figure*}

\begin{figure}
\centering
\includegraphics[width=\columnwidth]{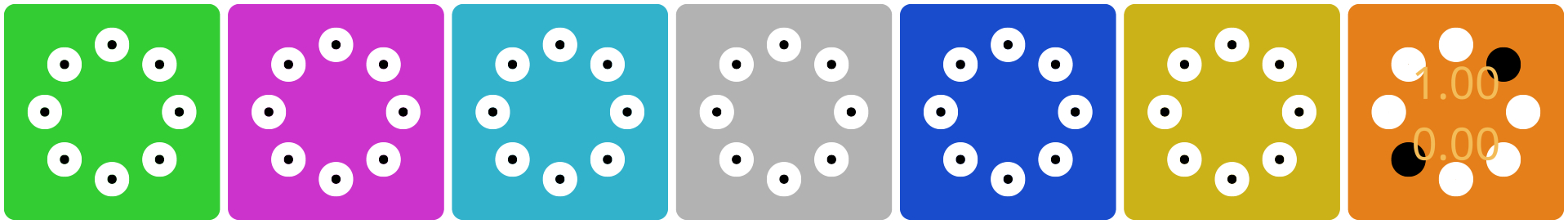}
\caption{The seven QCA cell types (left to right): four standard cells with different clock phase offsets, followed by an input cell, an output cell and a fixed-polarization cell.}
\label{fig:qcaalldrawn}
\end{figure}

The design view enables the creation and editing of larger QCA structures composed of individual cells (Fig.~\ref{fig:qcadesign}). The central area is occupied by the canvas holding the QCA cells. Configuration panels on the left provide, from top to bottom, the simulation settings (choice among the available simulation models and their parameters and constants), the layer settings (adding, removing and ordering layers, and selecting the cell architecture per layer), and the cell settings (cell type, clock phase offset, optional fixed polarization, position and textual label). Seven cell types are distinguished visually, following the conventions of the reference tool QCADesigner \citep{qcadesigner}: four standard cells with different clock phase offsets, input and output cells, and a cell with fixed polarization (Fig.~\ref{fig:qcaalldrawn}).

Cell architectures are defined by the number of quantum dots, the dot diameter, the dot placement radius and the cell side length (the dots lie at equal angles on a circle). Each layer refers to one architecture, so binary and ternary layers can coexist in one design. The cell panel edits all properties of the current selection at once, e.g., the clock zone of a whole wire.

The editor is a standalone Svelte component, reused in the analysis view (Section~\ref{sec:analysis}). It renders with Three.js \citep{threejs} on WebGL \citep{webgl} or WebGPU \citep{webgpu}, using instanced rendering \citep{instancedrendering}, since cells share their geometry, GPU-based object picking \citep{gpuicking} and on-demand redrawing, to keep the interaction fluid for large layouts. Cells are selected by clicking or dragging a region, moved, copied, pasted and deleted with the usual shortcuts, with undo and redo. Dragging while adding places a straight run of equally spaced cells, optionally snapped to the grid.

Designs can be exported as publication figures (\emph{File}~$\rightarrow$ \emph{Export figure}) in raster (JPEG, with an adjustable resolution scale) or vector (SVG, PDF) form, optionally restricted to the current selection and with or without the background grid. The vector export redraws every cell in a light ``paper'' theme with the cell-type colors of the editor and the dot occupancies of the current polarization, so the figures of this paper that show QCA layouts and cell states follow the same visual convention.

\subsection{The QCD design format}
\label{sec:qcd}

Before a design can be simulated and analyzed it must be persisted in a readable and robust form. We define the open QCD (quantum cellular design) format on top of JSON \citep{json}, which combines easy serialization of data structures with good human readability and ubiquitous tooling. The format is specified in the QCACore library and is therefore supported uniformly by all front ends. A QCD document consists of the following key properties:

\begin{itemize}
    \item \texttt{qca\_core\_version}: the semantic version of the QCACore library that wrote the file (e.g., 1.4.0), used for compatibility checks between tool versions;
    \item \texttt{cell\_architectures}: a map of cell architecture definitions; each architecture specifies the cell side length, the dot diameter, the number of quantum dots, the dot positions relative to the cell center and the tunneling topology (the list of tunnel-connected dot pairs);
    \item \texttt{layers}: a list of structure layers; each layer has a name, a vertical position ($z$), the identifier of the cell architecture used within the layer and the list of cells placed on it;
    \item cells: each cell carries a type (normal, input, output or fixed), a clock phase shift ($0^\circ$, $90^\circ$, $180^\circ$ or $270^\circ$), a dot occupancy distribution that encodes the polarization of fixed cells, an optional textual label, and a position and rotation on the layer;
    \item \texttt{simulation\_settings}: the logic modality (Section~\ref{sec:modality}), the identifier of the selected simulation model and, for every model used with the design, its model settings and clock-generator settings, together with an optional explicit input sequence (Section~\ref{sec:simulation});
    \item tool-specific properties, e.g., the version of the desktop application and the saved camera position, zoom and grid-snapping settings.
\end{itemize}

Cell positions are stored in nanometers in a right-handed two-dimensional coordinate system per layer; layer positions are likewise given in nanometers and cell rotations in degrees. Crucially, the explicit \texttt{cell\_architectures} section makes the cell geometry --- number of dots, dot diameter, placement radius, tunneling topology --- a first-class, machine-readable part of the design, which is a prerequisite for the robustness analysis of Section~\ref{sec:robustness-view}.

\subsection{Logic modality}
\label{sec:modality}

A four-dot cell has one polarization component and two stable states, A and B. An eight-dot cell has two components and four states (Section~\ref{sec:cells}). How these states are read is a modeling choice, which the framework makes explicit as the \emph{logic modality} of a design. \emph{Binary} logic uses only A and B, and an output in state C or D is not a valid value. \emph{Ternary} logic treats C and D as the same third value (logic $0$), so the two orientations of the zero state are interchangeable. \emph{Quaternary} logic keeps C and D apart as two distinct values. Ternary logic is thus quaternary logic with C and D merged. A design stores its modality in the simulation settings, and designs without one default to binary for four-dot and to ternary for eight-dot cells. The modality determines which input values the input generator enumerates (e.g., $3^k$ instead of $4^k$ combinations for $k$ ternary inputs), how the simulated cell states are labeled in truth tables and how the robustness engine scores them (Section~\ref{sec:robustness-view}). For example, the expected output of a majority gate with inputs A, C and D is C in ternary logic, whereas in quaternary logic the dominant component of the summed polarizations decides. The modality can be changed in the design view and with the \texttt{-{}-modality} option of the command-line conversion, without modifying the layout.

\subsection{Interoperability with QCADesigner}
\label{sec:qca-interop}

QCADesigner \citep{qcadesigner} and its energy-aware successor QCADesigner-E \citep{torres2018energy} store a design in a text format of nested blocks. QCACore reads and writes this format, so that QCADesigner designs open directly in the desktop application (\emph{File}~$\rightarrow$ \emph{Open design}) and designs with four-dot cells are written back (\emph{File}~$\rightarrow$ \emph{Export to QCADesigner}). The command-line tool converts between both formats (\texttt{qca-sim convert}). On import, every cell layer of QCADesigner becomes a layer of the QCD design. Cells whose dot layout differs (e.g., $45^\circ$ rotated cells) are placed in a layer of their own at the same height, the cell layers are stacked $11.5\,\mathrm{nm}$ apart (QCADesigner's default layer separation), clocks $0$--$3$ are mapped to phase offsets of $0^\circ$--$270^\circ$, and the exact dot positions and dot order are kept, so that the polarization of a cell reads the same in both tools. Crossover and vertical (via) cells are simulated as normal cells on their layers, as in QCADesigner, and keep their QCADesigner cell mode, so that they are written back unchanged on export. An imported design gets binary logic and the default settings of both QCADesigner engines: for the bistable model, tunneling energies of $3.8\times10^{-23}$ and $9.8\times10^{-22}\,\mathrm{J}$, QCADesigner's clock waveform, a radius of effect of $65\,\mathrm{nm}$, a relative permittivity of $12.9$ and in-place cell updates; for the coherence-vector model, additionally the temperature, relaxation time, time step and radius of effect of QCADesigner and the clock period of its exhaustive simulation ($70\,\mathrm{ps}$ divided by the $2^{k+1}$ clock periods of a design with $k$ inputs). With these settings, the two models reproduce the corresponding QCADesigner engines (Section~\ref{sec:validation}). Conversely, QCAForge designs with four-dot cells can be simulated in QCADesigner, so that layouts and results can be compared across tools in both directions.

\subsection{Simulation execution}
\label{sec:simulation}

A simulation can be launched directly in the desktop application or headlessly through the CLI tool, which accepts a QCD file as input. Every QCD file also carries the configuration parameters governing the simulation and the selected simulation model: the model settings (e.g., the relative permittivity, the maximum number of self-consistency iterations within a sample and their convergence tolerance, the cell update order of the bistable and ICHA models, and the temperature, relaxation time and time step of the coherence-vector model) and the clock-generator settings (the clock waveform and amplitude range, the physical clock period of the coherence-vector model, the number of samples per input combination, the number of clock cycles per combination and the number of extra settling periods). This design makes the simulation process precisely configurable and the experiments reproducible.

The cell update order of the bistable and ICHA models (Section~\ref{sec:models}) is selected in the model settings dialog of the desktop application from a drop-down list (sequential in the stored order, reverse, random, or simultaneous). In the QCD file it is stored as an integer code, \texttt{update\_order} ($0$--$3$), together with the seed of the random order (\texttt{update\_seed}) and the weight of the new state in the simultaneous update (\texttt{update\_mixing}, $0.5$ by default). Because the code is an ordinary numeric model setting, it is exported with the other parameters (Section~\ref{sec:parameter-export}) and can be swept by the robustness analysis as \texttt{model.update\_order}, e.g., to check whether a design operates correctly with every update order, both in the desktop application and with the command-line tool. If a QCD file does not contain the setting, the default of the model is used (sequential for the ICHA and simultaneous for the bistable model).

\begin{figure}
\centering
\includegraphics[width=0.85\columnwidth]{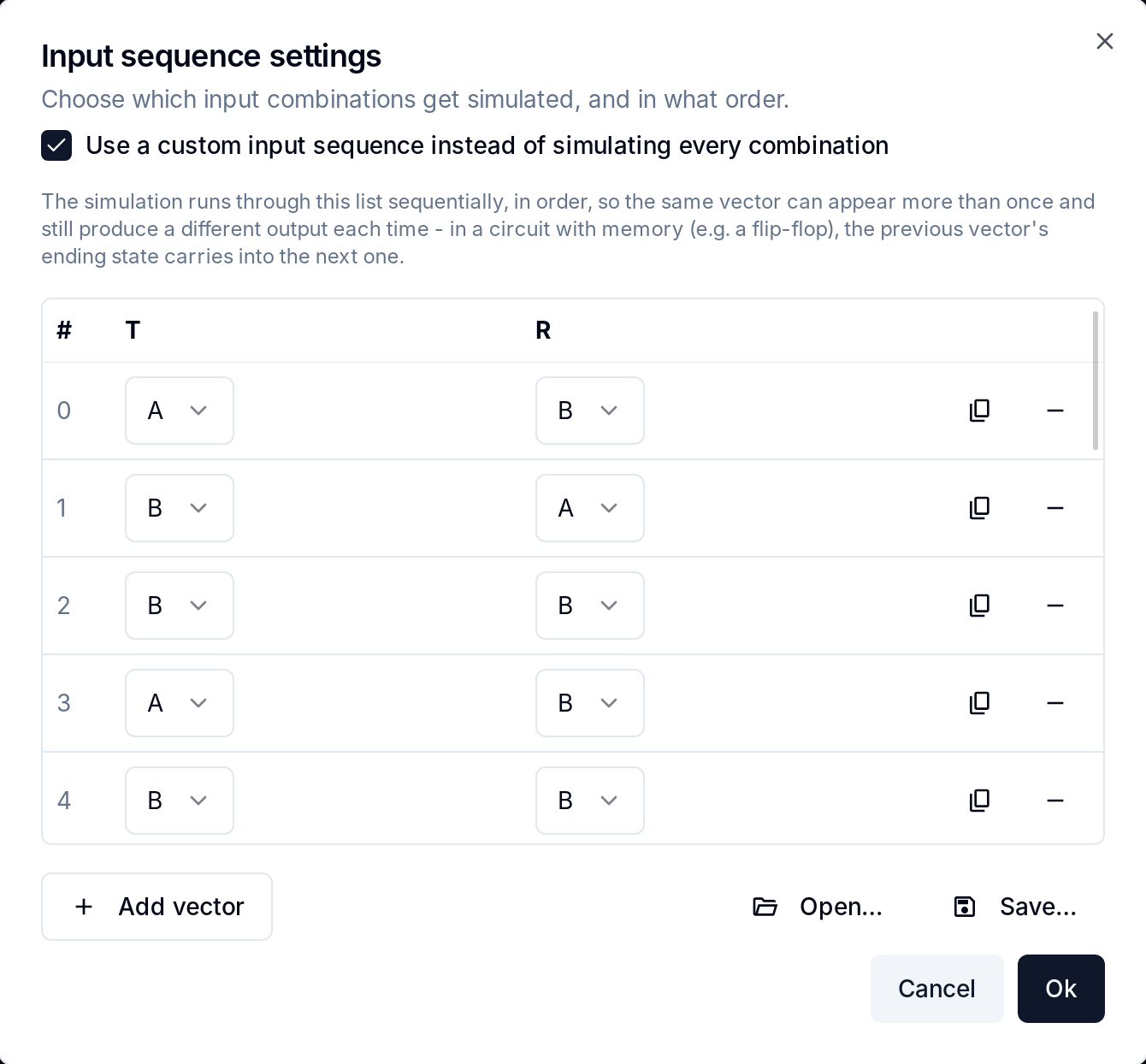}
\caption{Input sequence editor with the first commands $(T,R)$ of the test sequence of a ternary toggle flip-flop with reset.}
\label{fig:input-sequence}
\end{figure}

By default the input generator enumerates all $(2n)^k$ combinations of the $2n$ stable states of the $k$ input cells, where $n$ is the number of polarization components ($n=1$ for binary and $n=2$ for ternary cells), in A, B, C, D order (restricted to the values of the logic modality, Section~\ref{sec:modality}), and holds every combination for a fixed number of samples while the four clock phases rotate. The clock generator spreads these samples evenly over the clock cycles of the combination. The total number of samples of a simulation is thus fixed by the number of input combinations, the samples per combination and the extra settling periods, whereas the number of iterations needed in each sample varies with how quickly the cell states converge. Alternatively, an explicit, ordered \emph{input sequence} can be specified (and imported from or exported to CSV files). It serves to exercise sequential circuits with prescribed stimuli and to restrict the simulation to a reduced input set, e.g., to replay the input vectors of a QCADesigner simulation (Section~\ref{sec:validation}). The sequence is edited in a table with one column per input cell, in which vectors can be added, duplicated and removed (Fig.~\ref{fig:input-sequence}). The same vector may occur several times, which is essential for sequential circuits whose response depends on the state left by the previous vectors.

Since simulations can be time-consuming, the desktop application executes them on a separate thread, so the user can continue working while progress is reported, and it lets the user choose where the results are stored. The CLI tool provides equivalent live progress reporting with a dedicated terminal display. One simulation uses several cores wherever the result does not depend on the order of the cell updates: with the simultaneous update order, the cells of an iteration of the bistable and ICHA models are computed in parallel, as are the time steps of the cells of large designs in the coherence-vector model; a substantial speed-up results only for the ICHA model, which solves an eigenvalue problem for every cell (Section~\ref{sec:hpc}). The results are identical for any number of threads (Section~\ref{sec:perf-icha}).

\begin{figure}
\centering
\includegraphics[width=\columnwidth]{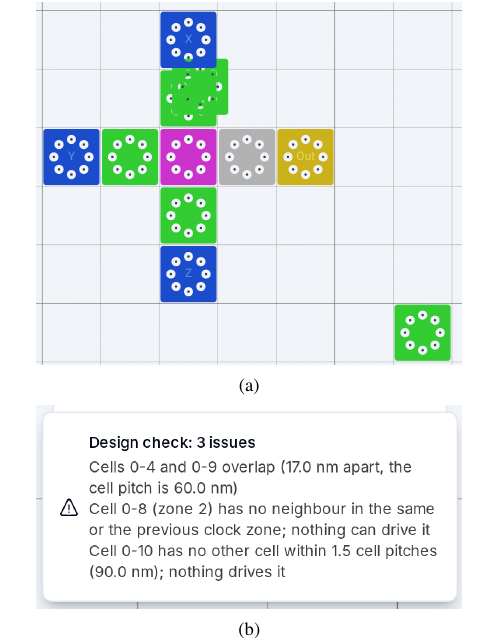}
\caption{Design check in the desktop application. (a)~The ternary majority gate of Fig.~\ref{fig:analysis-view} with three layout errors: a cell overlapping the upper input wire, the cell before the output moved to the next clock zone, so that nothing can drive the output, and an isolated cell. (b)~The notice shown when the simulation is started, which lists the findings (cells are identified by layer and index).}
\label{fig:design-check}
\end{figure}

\paragraph{Reliability safeguards} A simulation result is only as trustworthy as the layout and the convergence behind it. Before simulating, QCACore checks the design for problems that make a result meaningless or are easily overlooked, relative to the cell pitch of each layer (the median distance between nearest neighbors, so that the rules apply to $20\,\mathrm{nm}$ four-dot and $60\,\mathrm{nm}$ eight-dot cells alike): overlapping cells closer than half the pitch, simulated cells without another cell within $1.5$ pitches or without any neighbor that can drive them (an input or fixed cell, or a cell of the same or the preceding clock zone), clock phase shifts that are not multiples of $90^\circ$, missing, unlabeled or duplicate inputs and outputs, and an inconsistent logic modality. The desktop application reports the findings when it starts a simulation (Fig.~\ref{fig:design-check}), and the CLI tool reports them in \texttt{qca-sim sim} and in a separate \texttt{qca-sim check} command. After a simulation, a convergence report records the total and the largest number of iterations per sample, the number of samples that reached the iteration limit together with the first of them, and warnings of the model, such as a diverging time integration of the coherence-vector model. The desktop application warns when it opens results with unconverged samples, and the robustness engine counts the unconverged samples of every variant, so that results resting on unconverged samples are flagged instead of being scored silently.

\subsection{The QCS results format}
\label{sec:qcs}

During a simulation the polarization states of the cells are recorded once per sample, after the iterations of that sample have converged, together with the exact simulation configuration and the design itself, so that the output file is not merely a result dump but a self-contained research artifact with a clear provenance and verifiable results. To this end we define the QCS format as an extension of QCD. A QCS archive is a TAR container \citep{tar} --- chosen for its simple reading and writing with generic tools, its preservation of multi-file structure and its transparent support for subsequent compression --- consisting of three components and an optional fourth:

\begin{itemize}
    \item \texttt{design}: the originating design, identical in content to the QCD document;
    \item \texttt{metadata}: simulation metadata, namely the QCACore version of the simulator used, the start time and duration of the simulation, the number of simulated samples, the list of cells for which polarization traces are stored and the convergence report;
    \item \texttt{data}: a binary stream of clock values and polarizations in 64-bit floating-point representation, stored without interleaving;
    \item \texttt{energy}: for models that compute it (the coherence-vector model), the energy report: the energy every cell dissipated to the bath and exchanged with the clock and its neighbors, per clock cycle of the cell and over the whole simulation, with the sums over the circuit.
\end{itemize}

\subsection{Analysis}
\label{sec:analysis}

Analysis of the simulated structure is central to the research process, providing insight into the dynamics of the structure, hypothesis testing and the comparison of alternative configurations. It is supported, to different degrees, in all front ends.

\subsubsection{Visual analysis in the desktop application}
\label{sec:analysis-gui}

\begin{figure*}
\centering
\includegraphics[width=\textwidth]{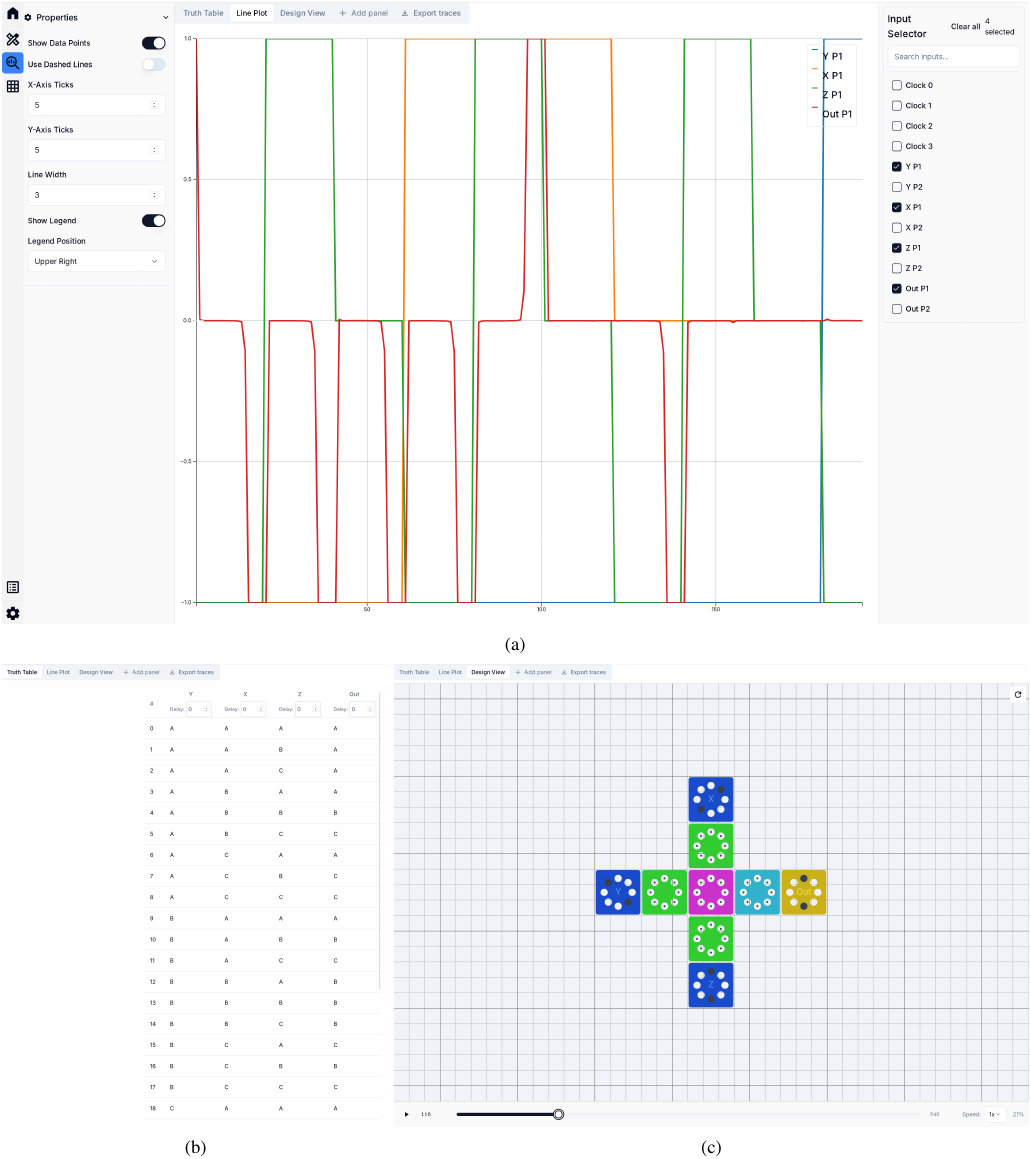}
\caption{Analysis view with the simulation results of the ternary majority gate. (a)~The signal plot (\emph{Line Plot} tab) with the polarization component $P_1$ of the three inputs and the output zoomed to the first ten input combinations, its properties panel (left) and the input selector (right); \emph{Export traces} above the plot writes the traces as CSV or VCD. (b)~The truth table (\emph{Truth Table} tab), with a clock delay per column. (c)~The structure view (\emph{Design View} tab), which shows the dot occupancies of all cells at the sample selected on the timeline below it. The timeline can be scrubbed or played back at different speeds.}
\label{fig:qca-line-plot}
\label{fig:analysis-view}
\end{figure*}

When a QCS file is loaded, its content is offered to a set of visualization components, which are opened as tabs of the analysis view. Further instances of any view can be added, e.g., to compare different signal selections (Fig.~\ref{fig:analysis-view}). A properties panel on the left adjusts the presentation of the active view, and an input selector on the right chooses the cells and signals it displays. Four views are currently provided. The \emph{signal plot} draws selected quantities --- clock signals and cell polarizations --- in the time domain (Fig.~\ref{fig:qca-line-plot}), with zooming and panning. For large files, where the number of samples exceeds the available pixels, min--max aggregation sampling preserves the characteristic extremes and trends while keeping the drawing fluid and undistorted. The \emph{truth table} view reports the computed logic states of the input and output cells, one row per input combination, using the state encoding A--D of Section~\ref{sec:cells} and the values of the logic modality. A cell's state in a clock zone is the majority vote over the samples in which the cell's clock is in the hold phase (clock threshold). A sample is assigned a state only if one polarization component exceeds $1-2\,t_{\mathrm{l}}$ in magnitude (logical threshold $t_{\mathrm{l}}$), and the zone is assigned a state only if the winning state occurs in a sufficient fraction of the samples (value threshold), otherwise the entry is undefined. A per-cell clock delay compensates the pipeline latency of cells in later clock zones. The \emph{structure view} reuses the design-editor component to display the simulated structure with the QCA cells colored according to their type. It is synchronized with a discrete timeline slider at the bottom of the interface, which supports both manual scrubbing and automatic playback at various speeds, enabling qualitative tracing of inter-cell interaction and polarization propagation through the structure. The \emph{energy} view, opened for simulations with an energy report, shows the energy dissipated to the bath per clock cycle and in total, the mean dissipated power, the per-cycle balance of the three flows of Eq.~(\ref{eq:cv-energy}) and the cells ranked by their dissipation.

\subsubsection{Scripted analysis}
\label{sec:analysis-cli}

A major advantage of the framework design is the possibility of automated analysis tailored to specific research needs. The CLI tool supports truth-table analysis directly: the \texttt{truth} command receives a QCS file and optional clock, logical and value thresholds and per-cell clock delays (given as \texttt{<cell label>:<cycles>}), analogously to the graphical tool, and prints an ordered table of input combinations and the corresponding logic states to standard output, ready for use in scripts and pipelines. The \texttt{export} command writes the clock signals and the polarization traces of the stored cells of a QCS file as CSV or as a value change dump (VCD) with real-valued signals over the sample index, which opens in waveform viewers such as GTKWave. The analysis view of the desktop application exports the same files. The open formats further allow advanced users to read and write designs and simulation data directly in their own tools. The accompanying Python scripts generate design variants (\texttt{gen\_designs.py}), run the simulations in parallel (\texttt{run\_sim.py}), score the truth tables against the expected logic functions (\texttt{analyze\_truth.py}) and plot correctness maps (\texttt{visualize\_truth.py}); \texttt{model\_params.py} reads the parameter export of Section~\ref{sec:parameter-export}, so that the scripts address parameters by the same identifiers as the desktop application.

\subsection{Model-parameter export}
\label{sec:parameter-export}

Robustness studies require that every quantity which may vary between experiments is addressable in a uniform way. QCAForge therefore collects all numeric parameters of a design and of its selected simulation model and assigns each a stable identifier:
\begingroup\raggedright % long identifiers: avoid stretched lines
\begin{itemize}
    \item \texttt{geometry.cell\_size}: the cell side length, which also sets the center-to-center inter-cell distance because all cell positions are scaled with it;
    \item \texttt{geometry.dot\_radius}, \texttt{geometry.dot\_diameter}: the distance of the dots from the cell center and the dot diameter;
    \item \texttt{geometry.layer\_z:<layer>}: the vertical position of a layer;
    \item \texttt{geometry.cell\_offset\_\{x,y\}:<label>}: the displacement of a labeled cell from its designed position;
    \item \texttt{model.<key>}, \texttt{clock.<key>}: every numeric model and clock-generator setting, whose names, descriptions, units and admissible ranges are taken from the model's option list;
    \item \texttt{defects.displacement}, \texttt{defects.rotation}, \texttt{defects.missing}, \texttt{defects.seed}: random fabrication defects of all simulated cells, namely the standard deviations of a normally distributed displacement in both directions and of a rotation, the probability that a normal cell is missing, and the seed of the random numbers.
\end{itemize}
\endgroup
\noindent The collection can be exported from the design view as a versioned JSON document (format \texttt{qcaforge-model-parameters}) that additionally contains the current model and clock settings and the cell architectures in use. The same identifiers and semantics are implemented in the desktop application's robustness analysis and in the Python scripts, so a sweep defined in one environment can be reproduced in the other.

\subsection{Robustness analysis}
\label{sec:robustness-view}

The robustness view of the desktop application automates the complete sweep--simulate--score pipeline without requiring Python or the CLI tool. The user selects a nominal design (the one open in the design view or a QCD file), one or two sweep parameters from the exported set together with their values (as \texttt{start:stop:step} ranges, up to $10{,}000$ points), the expected behavior and the truth-table settings (thresholds and per-cell clock delays). For every sweep point the engine derives a design variant from the nominal design (the cell size is applied first, so that cell displacements are relative to the rescaled layout), simulates it, extracts its truth table and scores it. The expected behaviors ported from the scripts are the wire (every output equals the input), the inverter, the majority gate, a ternary memorizing cell, a flip-flop and a ternary toggle flip-flop with reset (scored sequentially, each row against the previous output), and a generic \emph{reference} mode compares the output cells with the truth table of the unmodified nominal design, which makes any circuit analyzable without a hand-written specification. Simulated states are mapped to the values of the logic modality (in ternary logic, C and D are the same value), and the correctness $\eta\in[0,1]$ of a variant is the mean accuracy over its truth-table rows.

\begin{figure*}
\centering
\includegraphics[width=\textwidth]{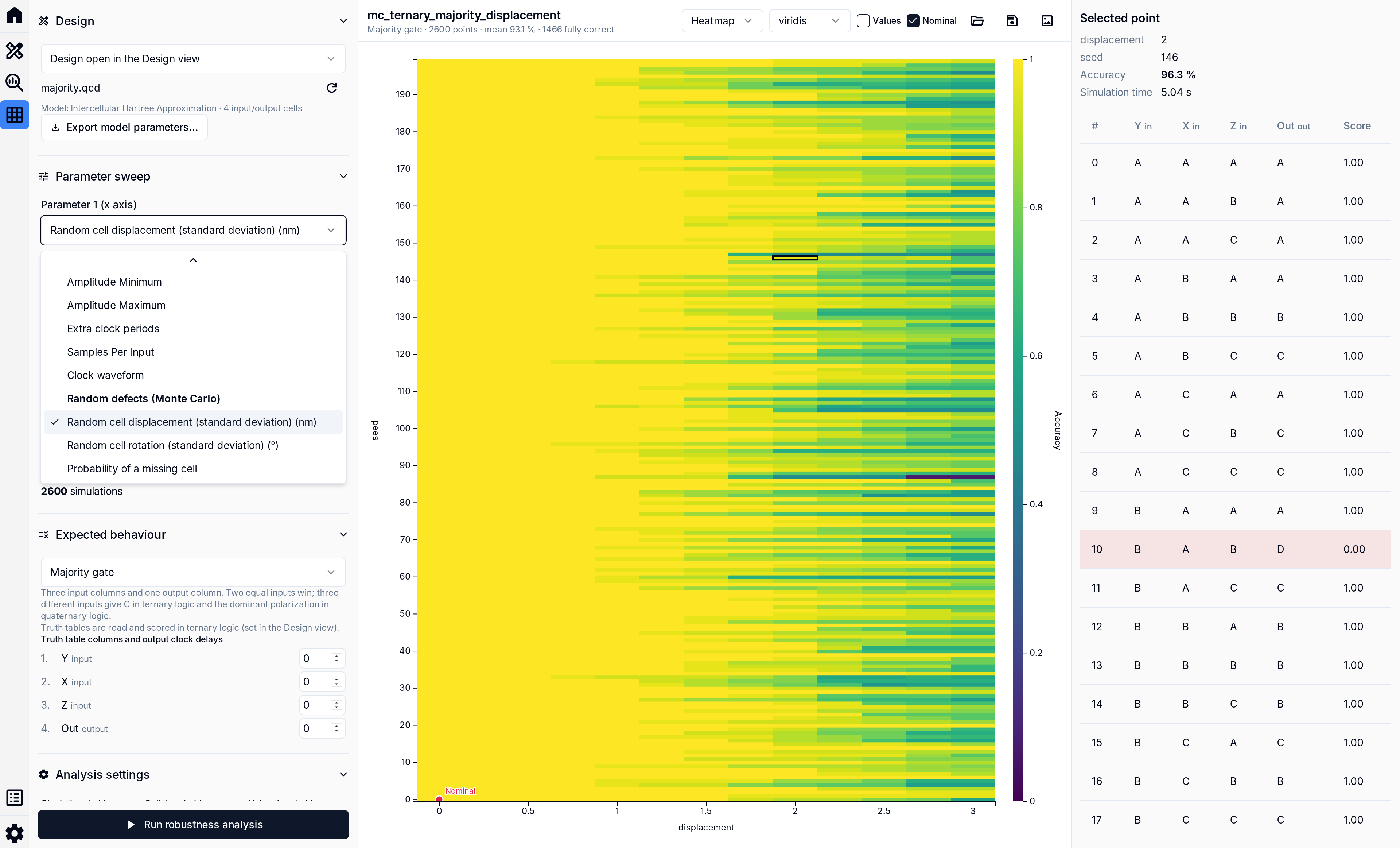}
\caption{Monte Carlo study of random cell displacements in the robustness view: the ternary majority gate with normally distributed displacements of $\sigma = 0$ to $3\,\mathrm{nm}$ (x axis) and $200$ samples per level (y axis, \texttt{defects.seed}), opened from the run file of the FRIDA study of Section~\ref{sec:usecase}. The parameter list (left, open) offers the defect parameters next to the geometry, model and clock parameters. The selected sample ($\sigma = 2\,\mathrm{nm}$, seed $146$) fails in one of the $27$ input combinations.}
\label{fig:robustness-mc}
\end{figure*}

The \texttt{defects.*} parameters turn a sweep into a Monte Carlo study of fabrication defects. The random displacement, rotation and removal of every simulated cell are derived from the seed and the cell's position in the design by a counter-based generator, so that a variant is reproducible on any machine and in any slice of a sweep, and the same seed perturbs the cells in the same directions at every defect level (common random numbers), which makes the levels directly comparable. Sweeping the defect level against \texttt{defects.seed} thus simulates one Monte Carlo sample per seed, and \texttt{qca-sim robustness summary --per-x} reports, for every level, the yield (the fraction of fully correct samples) with its $95\,\%$ Wilson confidence interval, the mean correctness and the number of samples with unconverged iterations. Fig.~\ref{fig:robustness-mc} shows such a study in the robustness view.

\begin{figure*}
\centering
\includegraphics[width=\textwidth]{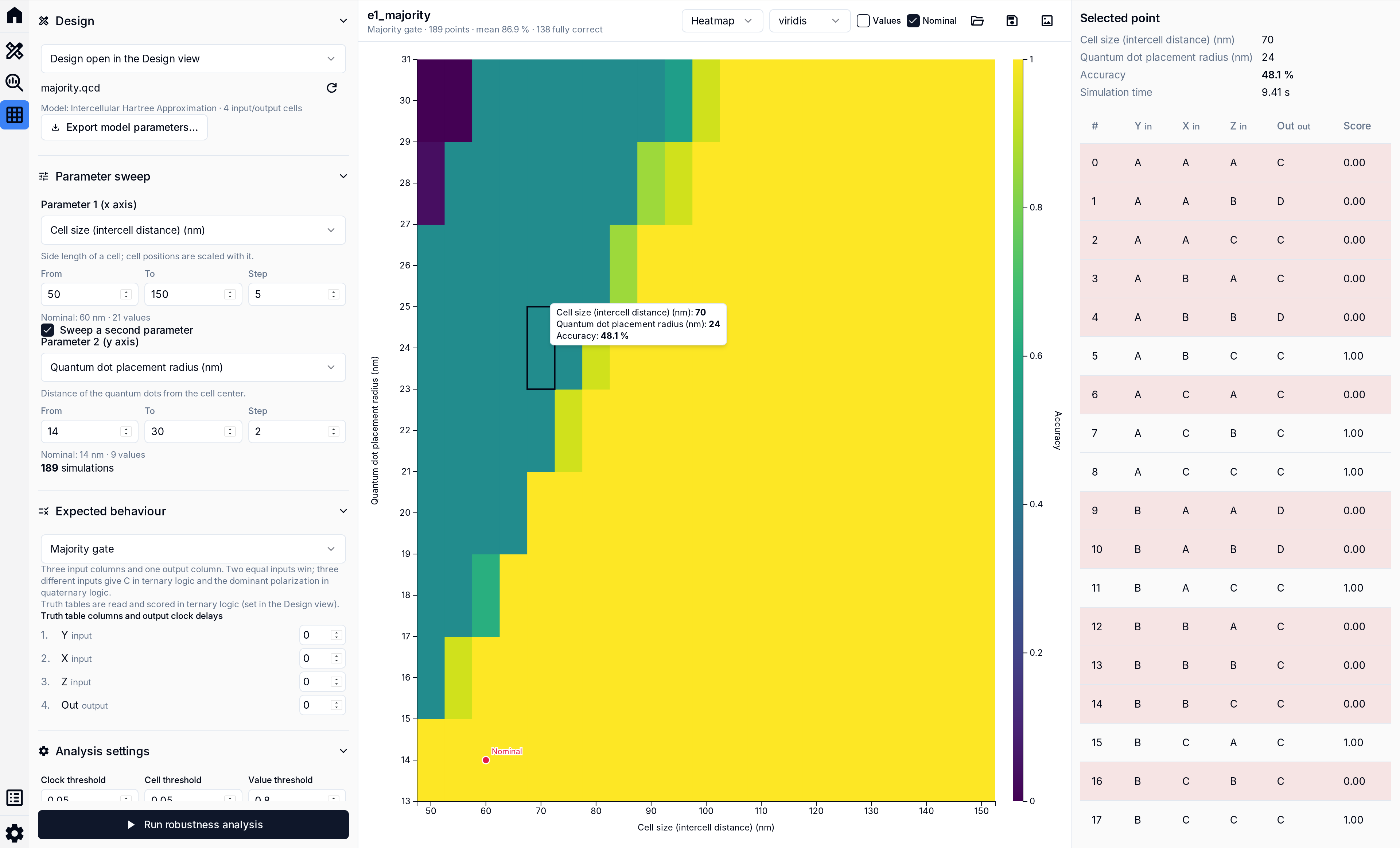}
\caption{Robustness view with a global cell-geometry sweep of a ternary majority gate, opened from the run file of the FRIDA campaign (Section~\ref{sec:hpc}). Left: nominal design, swept parameters with their ranges and expected behavior. Center: correctness heat map over the inter-cell distance and the dot placement radius, with the nominal architecture marked and the parameters of the variant under the mouse pointer. Right: the truth table of the selected variant ($d=70\,\mathrm{nm}$, $r=24\,\mathrm{nm}$, correctness $48.1\,\%$) with the score of every row. Incorrect rows are highlighted.}
\label{fig:robustness-view}
\end{figure*}

The variants are distributed over a pool of worker threads (by default one per available core), and the results stream into the view while the analysis runs. They are shown as a heat map or contour plot over the one or two swept parameters, with a selectable color map, optional value labels and a marker at the nominal design. Hovering over a variant shows its parameters and correctness, and selecting it reveals its truth table with the per-row accuracy. Runs can be saved and reopened as JSON, exported as CSV files compatible with the scripts, merged multiplicatively into aggregate maps and exported as figures, and the QCD and QCS files of all variants can optionally be retained for detailed inspection in the analysis view. The engine itself is part of QCACore and is shared with the CLI tool: sweeps that exceed a workstation, including sweeps with more than $10{,}000$ points, are exported from the view as Slurm jobs for an HPC cluster, and the partial results of such a job are opened and merged in the same view (Section~\ref{sec:hpc}). Figure~\ref{fig:robustness-view} shows the view with a completed sweep of the majority gate. Section~\ref{sec:usecase} gives an example.

\subsection{Software quality and distribution}
\label{sec:quality}

All components are open source under the MIT license. The applications were developed with the assistance of the AI assistant Claude (Anthropic) \citep{claude}, which generated and revised source code, tests and build scripts from specifications given by the authors. Every change was reviewed by the authors and checked with the tests described below and with the validation of Section~\ref{sec:validation}. The core library and the desktop back end contain unit tests of the data model, the file formats and the truth-table scoring. The latter are checked against reference outputs of the Python scripts so that the desktop and scripted analyses remain consistent, and the front-end logic is tested with Vitest. Further tests check that the kink energy and the clock waveform equal those of QCADesigner, that imported designs receive QCADesigner's settings, that a QCADesigner design survives an export and re-import, and that the density-matrix equation of the coherence-vector model reduces to the coherence-vector equation for two-state cells. The validation harness of Section~\ref{sec:validation} reruns the comparison with QCADesigner. A continuous integration pipeline on GitHub Actions builds and tests the code on every change, and tagged releases automatically produce installers for Windows and Linux. The robustness engine is part of QCACore and is exposed both in the robustness view and as the \texttt{qca-sim robustness} command, so sweeps prepared and inspected in the GUI can be executed unattended on servers or computing clusters and their run files reopened in the robustness view (Section~\ref{sec:hpc}). QCASim releases additionally provide statically linked Linux binaries and a container image for this purpose, and the pipeline verifies on every change that a sweep split into slices and merged yields exactly the same results as a single run.

\section{Validation}
\label{sec:validation}

A simulation framework is useful for comparative research only if its models are known to reproduce established results. We therefore validated QCAForge against QCADesigner, the de facto reference for binary QCA, on a public benchmark set and on large layouts generated by design automation, validated the energy estimates against QCADesigner-E, checked the consistency of the three models on ternary structures, and compared the ICHA model with exact calculations.

\subsection{Benchmark and method}
\label{sec:val-method}

The benchmark consists of the 19 example circuits distributed with QCADesigner-E \citep{qcadesignere_software}: wires, an inverter, AND, OR, NAND and NOR gates, three majority-gate layouts, a fan-out, an XOR gate, a multiplexer, a D latch, a ten-inverter chain, a crossover and two full adders (Table~\ref{tab:validation}). Several of them use $45^\circ$ rotated cells and cross wires through crossover and via cells on up to three layers. For every circuit, QCADesigner's exhaustive verification was run with its default options for the bistable and the coherence-vector engines by a headless program built from the QCADesigner-E sources, which writes all input, output and clock traces. In this mode, QCADesigner applies $2^{k+1}$ input vectors to a circuit with $k$ inputs, one per clock period, so that every vector is applied twice. The same circuits were imported into QCAForge (Section~\ref{sec:qca-interop}) and simulated with the imported settings and, as an explicit input sequence, the input vector of every clock period read from QCADesigner's traces. Each output was decoded once per clock period in both tools, as the mean polarization over a window in the middle of the hold phase of its clock zone ($0.30$--$0.45$ of the period after the start of its hold, i.e., shifted by a quarter period per zone) and then as logic $1$ ($P > 0.5$), $0$ ($P < -0.5$) or undefined. The decoded values were compared clock period by clock period, and in the second application of the input vectors, in which the clocked pipeline holds only values computed from applied inputs (in the first periods, the outputs still show the unpolarized initial state). The harness, consisting of the headless QCADesigner program and a comparison script, is part of the QCASim repository (directory \texttt{validation/qcadesigner}) and reproduces all results of this section with one command per model.

\begin{table*}
\centering
\caption{Validation on the 19 example circuits of QCADesigner-E. \emph{Cells}, \emph{Layers}, \emph{In/Out}: number of cells, number of layers after the import into QCAForge, and number of inputs and outputs. \emph{Output values agreeing with QCADesigner}: decoded output values (one per output and clock period, in the second application of the input vectors) that are equal in QCAForge and QCADesigner. The bistable model of QCAForge is compared with QCADesigner's bistable engine, and its coherence-vector and ICHA models with QCADesigner's coherence-vector engine. \emph{Coherence-vector run time}: duration of a coherence-vector simulation in QCADesigner and in QCAForge (median of three runs on one core of a $2.1\,\mathrm{GHz}$ Intel Xeon virtual machine).}
\label{tab:validation}
\footnotesize
\setlength{\tabcolsep}{4pt}
\begin{tabular}{@{}l r r c r r r r r@{}}
\toprule
 & & & & \multicolumn{3}{c}{Output values agreeing with QCADesigner} & \multicolumn{2}{c}{Coherence-vector run time (s)} \\
\cmidrule(lr){5-7}\cmidrule(l){8-9}
Circuit & Cells & Layers & In/Out & Bistable & Coh.\ vector & ICHA & QCADesigner & QCAForge \\
\midrule
\texttt{SQUARES\_FullAdder} & 343 & 3 & 3/2 & 16/16 & 16/16 & 16/16 & 40.8 & 15.2 \\
\texttt{SQUARE\_DoubleWire} & 30 & 1 & 2/2 & 8/8 & 8/8 & 8/8 & 3.3 & 1.0 \\
\texttt{SQUARE\_MAJ} & 29 & 1 & 3/1 & 8/8 & 8/8 & 8/8 & 2.8 & 1.1 \\
\texttt{USE\_10inChain} & 135 & 1 & 1/1 & 2/2 & 2/2 & 0/2 & 15.4 & 5.9 \\
\texttt{USE\_D-L} & 84 & 1 & 2/1 & 4/4 & 4/4 & 4/4 & 8.7 & 3.5 \\
\texttt{USE\_FullAdder} & 423 & 3 & 3/2 & 16/16 & 16/16 & 12/16 & 52.1 & 17.1 \\
\texttt{USE\_MAJ\_classic} & 29 & 1 & 3/1 & 8/8 & 8/8 & 8/8 & 3.0 & 1.1 \\
\texttt{USE\_MUX} & 77 & 1 & 3/3 & 24/24 & 24/24 & 24/24 & 7.7 & 3.2 \\
\texttt{USE\_Maj} & 27 & 1 & 3/1 & 8/8 & 8/8 & 6/8 & 2.4 & 1.1 \\
\texttt{USE\_XOR} & 89 & 3 & 2/5 & 17/17 & 17/17 & 17/17 & 8.9 & 3.4 \\
\texttt{USE\_and} & 24 & 1 & 2/1 & 4/4 & 4/4 & 4/4 & 2.0 & 0.8 \\
\texttt{USE\_crossover} & 34 & 3 & 2/2 & 8/8 & 8/8 & 8/8 & 3.1 & 1.2 \\
\texttt{USE\_fanout} & 26 & 1 & 1/2 & 4/4 & 4/4 & 4/4 & 2.7 & 1.2 \\
\texttt{USE\_inv} & 18 & 1 & 1/1 & 2/2 & 2/2 & 2/2 & 1.6 & 0.7 \\
\texttt{USE\_nand} & 32 & 1 & 2/1 & 3/3 & 3/3 & 3/3 & 2.8 & 1.1 \\
\texttt{USE\_nor} & 32 & 1 & 2/1 & 3/3 & 3/3 & 3/3 & 3.0 & 1.0 \\
\texttt{USE\_or} & 24 & 1 & 2/1 & 4/4 & 4/4 & 4/4 & 1.9 & 0.8 \\
\texttt{USE\_wire} & 15 & 1 & 1/1 & 2/2 & 2/2 & 2/2 & 1.0 & 0.5 \\
\texttt{USE\_wire\_bent} & 15 & 3 & 1/1 & 2/2 & 2/2 & 2/2 & 1.3 & 0.5 \\
\midrule
Total & & & & 143/143 & 143/143 & 135/143 & 164.4 & 60.5 \\
\bottomrule
\end{tabular}
\end{table*}

\subsection{Results}
\label{sec:val-results}

\begin{figure}
\centering
\includegraphics[width=\columnwidth]{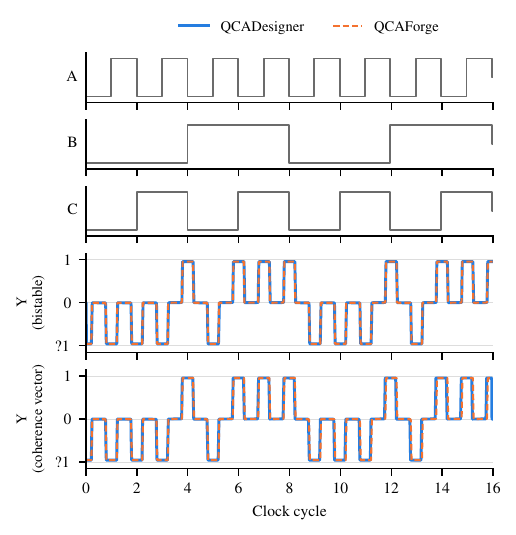}
\caption{Inputs and output of the majority gate \texttt{USE\_MAJ\_classic} in QCADesigner's exhaustive verification and in QCAForge (same input sequence, 16 clock periods), with the bistable models (middle) and the coherence-vector models (bottom) of both tools.}
\label{fig:validation-trace}
\end{figure}

Table~\ref{tab:validation} summarizes the comparison. With the imported settings, the bistable model reproduces all $143$ decoded output values of QCADesigner's bistable engine and the coherence-vector model all $143$ values of QCADesigner's coherence-vector engine, on every circuit, including those with rotated cells and three-layer crossings. The agreement extends to the continuous polarizations: the hold-window means of the outputs differ from QCADesigner's by at most $5\times10^{-6}$ for the bistable model, which is the precision with which QCADesigner writes its traces, and by at most $1.5\times10^{-3}$ (typically $10^{-5}$) for the coherence-vector model. Figure~\ref{fig:validation-trace} shows the output of a majority gate over the whole simulation in both tools; the traces are indistinguishable. Over all clock periods, including the first application of the input vectors, $285$ (bistable) and $279$ (coherence vector) of $291$ values agree. All differences occur in the first clock periods of the XOR gate and the full adders and, for the coherence-vector model, also of the multiplexer, the D latch and the ten-inverter chain, before the first applied inputs reach the outputs, and stem from the different initial states. The bistable comparison used QCADesigner's sequential cell order. With its default random order, $141$ of the $143$ values agree, because the output of the ten-inverter chain depends on the order in which the cells are updated, in QCADesigner as in QCAForge.

Two details of the coherence-vector model turned out to matter. First, QCADesigner selects the neighbors of a cell strictly within the radius of effect. On its $20\,\mathrm{nm}$ grid, the default radius of $80\,\mathrm{nm}$ coincides with the distance to the fourth cell of a straight wire, and including that cell changes the output of \texttt{USE\_Maj}. Second, QCADesigner's implementation of Eq.~(\ref{eq:cv-motion}) differs from the standard form in the signs of two precession terms and uses $\hbar|\boldsymbol{\Omega}|/k_BT$ instead of $\hbar|\boldsymbol{\Omega}|/2k_BT$ in the time derivative; QCAForge implements the standard form. Because the relaxation time is short compared with a clock period, the cells follow their instantaneous equilibrium closely, and neither difference changes an output.

QCADesigner has no ICHA model, and its coherence-vector engine is the closest reference. The ICHA model agrees with it on $135$ of the $143$ values and on $16$ of the $19$ circuits. The ICHA polarizations saturate at $\pm1$, whereas the coherence-vector polarizations reach about $\pm0.95$ at QCADesigner's hold energy. The differences concern three layouts: the ten-inverter chain, whose output depends on the cell update order; \texttt{USE\_Maj}, in which the wire of input A ends in line with the output wire, one empty site away, so that the output follows A in the ICHA model; and \texttt{USE\_FullAdder}, which crosses its wires through via cells on three layers ($12$ of $16$ values agree).

The last two differences stem from the range of the interaction rather than from the cell models. The ICHA model adds the potentials of all cells of a design in Eq.~(\ref{eq:hamilton-inter-sub}), whereas QCADesigner's engines consider only the cells within the radius of effect. When the radius of the coherence-vector model is enlarged from $80$ to $120$ or $200\,\mathrm{nm}$, its outputs on both circuits become identical to those of the ICHA model, and over the whole benchmark the coherence-vector model with a radius of $120\,\mathrm{nm}$ agrees with the ICHA model on $141$ of the $143$ values, on every circuit except the ten-inverter chain. Both layouts therefore operate as intended only because the truncated interaction ignores the farther cells of the in-line input wire and of the stacked layers; with the complete Coulomb interaction they fail. A radius of effect, chosen for speed, can thus make marginal layouts appear correct, which a comparison across models and interaction ranges exposes.

\subsection{Large layouts generated by fiction}
\label{sec:val-large}

The benchmark circuits of Table~\ref{tab:validation} have at most $423$ cells and were drawn by hand. To test the importer and the models on layouts as they come out of design automation, we synthesized nine benchmark functions with fiction \citep{walter2019fiction} (pyfiction 0.8.0): the ISCAS-85 circuit c17, ripple-carry adders of one to four bits, a 4:1 multiplexer, 4- and 6-input parity functions and a 2-bit multiplier, written with AND, OR and NOT gates, placed and routed with fiction's orthogonal algorithm on the 2DDWave clocking scheme \citep{vankamamidi2008twodimensional} with the QCA ONE gate library \citep{reis2016qcaone}, and written as QCADesigner files of $492$ to $7{,}872$ cells (Table~\ref{tab:large}). The layouts were imported unchanged and simulated with the harness of Section~\ref{sec:val-method}. In addition to comparing the tools, we checked the decoded outputs against the logic function of every circuit. Because the inputs of a 2DDWave layout sit in different clock zones, every input reaches an output with its own latency of several clock cycles. The check therefore takes the latency of each input from the clock phases between its tile and the output tile, adjusted by one or two cycles where that matches more cycles, and counts only the cycles of the second pass in which every input has reached the output.

\begin{table*}
\centering
\caption{fiction layouts (QCA ONE gate library, 2DDWave clocking) simulated with QCAForge and QCADesigner: number of inputs, gates and cells; decoded output values in the second pass that equal the circuit's logic function, for the bistable models (QCAForge with sequential cell updates; QCADesigner with sequential and with its default random cell order, and with a corrected convergence test and $100$ samples per clock period) and the coherence-vector models (QCADesigner's 3- and 4-bit adders with every time step recorded instead of its $3{,}000$ samples); and the duration of a coherence-vector simulation (seconds, one run, one core of the virtual machine of Section~\ref{sec:perf-qcad}).}
\label{tab:large}
\footnotesize
\setlength{\tabcolsep}{2.9pt}
\begin{tabular}{@{}l r r r r r r r r r r r@{}}
\toprule
 & & & & \multicolumn{4}{c}{Bistable: correct output values} & \multicolumn{2}{c}{Coh.\ vector: correct} & \multicolumn{2}{c}{Coh.\ vector (s)} \\
\cmidrule(lr){5-8}\cmidrule(lr){9-10}\cmidrule(l){11-12}
Circuit & In & Gates & Cells & QCAForge & QCAD seq. & QCAD rand. & QCAD corr. & QCAForge & QCAD & QCAD & QCAForge \\
\midrule
c17 & 5 & 14 & 492 & 64/64 & 56/64 & 61/64 & 64/64 & 64/64 & 63/64 & 52 & 22 \\
parity (4 in) & 4 & 16 & 631 & 16/16 & 16/16 & 16/16 & 16/16 & 16/16 & 16/16 & 76 & 27 \\
multiplier (2 bit) & 4 & 20 & 1{,}133 & 63/63 & 63/63 & 63/63 & 63/63 & 63/63 & 63/63 & 134 & 45 \\
adder (1 bit) & 3 & 17 & 906 & 13/13 & 13/13 & 13/13 & 13/13 & 13/13 & 13/13 & 107 & 39 \\
4:1 multiplexer & 6 & 14 & 1{,}034 & 64/64 & 36/64 & 53/64 & 64/64 & 64/64 & 62/64 & 143 & 51 \\
parity (6 in) & 6 & 26 & 1{,}348 & 64/64 & 32/64 & 44/64 & 64/64 & 64/64 & 62/64 & 161 & 59 \\
adder (2 bit) & 5 & 33 & 2{,}609 & 94/94 & 78/94 & 93/94 & 94/94 & 94/94 & 94/94 & 318 & 114 \\
adder (3 bit) & 7 & 49 & 4{,}931 & 509/509 & 280/509 & 308/509 & 509/509 & 509/509 & 195/509 & 760 & 274 \\
adder (4 bit) & 9 & 65 & 7{,}872 & 2{,}557/2{,}557 & 1{,}118/2{,}557 & 1{,}291/2{,}557 & 2{,}557/2{,}557 & 2{,}557/2{,}557 & 955/2{,}557 & 1620 & 479 \\
\bottomrule
\end{tabular}
\end{table*}

In the bistable model, QCAForge reproduces the logic function of every layout in every decoded clock period, including all $2{,}557$ output values of the 4-bit adder with $7{,}872$ cells (Table~\ref{tab:large}). QCADesigner's bistable engine does so for only three of the nine layouts. On c17, the multiplexer, the 6-input parity function and the 2- to 4-bit adders it decodes up to $56\,\%$ of the output values wrongly with the sequential cell order, and up to $50\,\%$ with its default random order. The cause is the convergence test noted in Section~\ref{sec:perf-qcad}: QCADesigner overwrites its stability flag with the result of every cell, contrary to the comment in its source code, so the iterations of a sample stop as soon as the last cell updated in an iteration has converged, before the polarization has propagated through a long pipeline. With this line corrected (the patch is part of the harness), QCADesigner reproduces QCAForge's outputs on the other seven layouts. On the 3- and 4-bit adders it additionally needs $100$ samples per clock period instead of the $50$ and $12.5$ that its default of $12{,}800$ samples per simulation provides. It then agrees with QCAForge in every decoded value of all nine layouts. QCAForge requires every cell to converge in every sample and reports samples that reach the iteration limit (Section~\ref{sec:simulation}); none did, although the 4-bit adder needed up to $91$ of the $100$ iterations allowed.

In the coherence-vector model, QCAForge again reproduces every logic function, and QCADesigner agrees with it on $374$ of the $379$ decoded values of the seven layouts with up to six inputs. The other five lie in the last one or two clock periods of c17, the multiplexer and the 6-input parity function, whose output hold phase ends after the last sample QCADesigner records. The 3- and 4-bit adders are different. Their exhaustive simulations give clock periods of only $273$ and $68\,\mathrm{fs}$, and QCADesigner's coherence-vector engine decodes only $38$ and $37\,\%$ of their output values correctly, even when every time step is recorded. QCAForge, which integrates the same clocks and input sequences, reproduces the logic functions, and on the 3-bit adder it does so also with QCADesigner's signs of the precession terms (Section~\ref{sec:val-results}). We have not traced this difference further. QCAForge is $2.4$ to $3.4$ times faster on every layout and needs $8.0$ instead of $27\,\mathrm{min}$ for the 4-bit adder.

\subsection{Energy dissipation}
\label{sec:val-energy}

QCADesigner-E \citep{torres2018energy} extends QCADesigner's coherence-vector engine with the same three energy flows and serves as the reference for the energy estimates. A second headless program, built from the QCADesigner-E sources, runs its energy engine in vector-table mode and writes the energies of every cell for each clock cycle that QCADesigner-E reports. Every circuit was simulated with all input combinations in counting order, repeated to at least eight vectors, one per clock period of $4\,\mathrm{ps}$, with QCADesigner-E's Gaussian clock ($1\,\mathrm{ps}$ flanks) and its default options ($1\,\mathrm{K}$, relaxation time $1\,\mathrm{fs}$, Euler integration, radius of effect $80\,\mathrm{nm}$). QCAForge simulated the imported circuits with the same vectors, the same settings and a clock waveform that reproduces QCADesigner-E's, and the same clock cycles of every cell were taken from its energy report.

The two tools evaluate the flows of a time step differently: QCAForge from the state at the start of the step, QCADesigner-E from the state at its end. Because the state relaxes by a fraction $h/\tau$ of its distance from equilibrium in a step $h$, the bath term of QCADesigner-E is smaller by about this fraction, and its three flows do not add up to the change of the cell energy (QCADesigner-E reports the imbalance as the error of its estimate). QCAForge offers QCADesigner-E's evaluation as a model setting. With it, the dissipated energy agrees with QCADesigner-E to within $0.8\,\%$ on 18 of the 19 circuits and to within $0.03\,\%$ over the whole benchmark (Table~\ref{tab:energy}). The median difference per cell is at most $0.2\,\%$ on every circuit, and the energies given to the clock and to the neighbors agree to the same precision. The exception is the D latch ($+4.1\,\%$), whose feedback loop holds a state that depends on the cell update order, sequential and random in QCADesigner-E and simultaneous in QCAForge. With its own evaluation, QCAForge's estimates are $11\,\%$ higher at the default time step of $0.1\,\mathrm{fs}$. The difference is proportional to the time step and falls to $5.2$, $2.0$ and $1.0\,\%$ (median over the circuits) at $0.05$, $0.02$ and $0.01\,\mathrm{fs}$, so both evaluations converge to the same energy. QCAForge's estimate is the less sensitive one: from $0.1$ to $0.02\,\mathrm{fs}$ it changes by a median of $3.3\,\%$, QCADesigner-E's by $12.5\,\%$.

\begin{table}
\centering
\caption{Energy dissipated to the thermal bath on the 19 example circuits of QCADesigner-E (sum over all cells and the reported clock cycles, $8$ or $16$ input vectors, one per clock period of $4\,\mathrm{ps}$) according to QCADesigner-E (time step $h = 0.1\,\mathrm{fs}$), and the relative difference of QCAForge with QCADesigner-E's evaluation of the energy flows (end of step) and with its own (start of step), at $h = 0.1\,\mathrm{fs}$ and, for the latter, also at $h = 0.02\,\mathrm{fs}$ (both tools).}
\label{tab:energy}
\footnotesize
\setlength{\tabcolsep}{3pt}
\begin{tabular}{@{}l r r r r@{}}
\toprule
 & QCADesigner-E & \multicolumn{3}{c}{QCAForge (\%)} \\
\cmidrule(l){3-5}
Circuit & (meV) & End & Start & Start, $0.02\,\mathrm{fs}$ \\
\midrule
\texttt{SQUARES\_FullAdder} & 44.89 & $-0.5$ & $+10.5$ & $+1.5$ \\
\texttt{SQUARE\_DoubleWire} & 4.82 & $0.0$ & $+11.1$ & $+2.0$ \\
\texttt{SQUARE\_MAJ} & 7.94 & $0.0$ & $+11.1$ & $+2.0$ \\
\texttt{USE\_10inChain} & 13.89 & $0.0$ & $+11.1$ & $+2.0$ \\
\texttt{USE\_D-L} & 15.89 & $+4.1$ & $+15.6$ & $+6.2$ \\
\texttt{USE\_FullAdder} & 47.46 & $-0.5$ & $+10.6$ & $+1.6$ \\
\texttt{USE\_MAJ\_classic} & 7.94 & $0.0$ & $+11.1$ & $+2.0$ \\
\texttt{USE\_MUX} & 14.83 & $-0.3$ & $+10.8$ & $+1.7$ \\
\texttt{USE\_Maj} & 5.72 & $0.0$ & $+11.1$ & $+2.0$ \\
\texttt{USE\_XOR} & 16.42 & $-0.2$ & $+10.9$ & $+1.8$ \\
\texttt{USE\_and} & 6.08 & $0.0$ & $+11.1$ & $+2.0$ \\
\texttt{USE\_crossover} & 5.54 & $-0.8$ & $+10.2$ & $+1.2$ \\
\texttt{USE\_fanout} & 4.05 & $0.0$ & $+11.1$ & $+2.0$ \\
\texttt{USE\_inv} & 2.82 & $0.0$ & $+11.1$ & $+2.0$ \\
\texttt{USE\_nand} & 6.80 & $0.0$ & $+11.1$ & $+2.0$ \\
\texttt{USE\_nor} & 6.85 & $0.0$ & $+11.1$ & $+2.0$ \\
\texttt{USE\_or} & 6.14 & $0.0$ & $+11.1$ & $+2.0$ \\
\texttt{USE\_wire} & 2.55 & $0.0$ & $+11.1$ & $+2.0$ \\
\texttt{USE\_wire\_bent} & 2.54 & $0.0$ & $+11.1$ & $+2.0$ \\
\midrule
Total & 223.16 & $0.0$ & $+11.1$ & \\
\bottomrule
\end{tabular}
\end{table}

\subsection{Consistency of the models on ternary structures}
\label{sec:cross-model}

For multi-valued QCA there is no reference tool with comparable models. We therefore compared the three models of QCAForge with each other on five elementary ternary structures built from eight-dot cells with a $60\,\mathrm{nm}$ pitch (wire, clocked wire, symmetric inverter, classical and diagonal majority gate) and on a ternary memorizing cell \citep{memorycell}. With a hold energy and a temperature close to zero, the coherence-vector model of Eq.~(\ref{eq:cv-density}) yields exactly the same ternary truth tables as the ICHA model for all five elementary structures, including the 27 input combinations of the majority gates and the alternation of the zero states C and D along a wire. With QCADesigner's hold energy and temperature, the outputs remain correct in sign but too weakly polarized to be decoded, because the kink energies between $60\,\mathrm{nm}$ cells are much smaller than between QCADesigner's $20\,\mathrm{nm}$ cells. The generalized bistable model, with the clock range of the ICHA simulations (a hold energy close to zero and $2\,\mathrm{meV}$ in the relax phase), likewise reproduces the truth tables of the ICHA model for all five structures, with the sequential as well as with the simultaneous update order. With its default relax energy of $10^{-19}\,\mathrm{J}$, released eight-dot cells lose their polarization entirely, and the clocked wire does not propagate its input. Both generalizations of QCADesigner's models are thus consistent with the quantum-mechanical model on the building blocks of ternary circuits. The memorizing cell behaves differently. With the sequential update order, the ICHA model operates it correctly ($\eta = 1$, scored as in Section~\ref{sec:robustness-view}) for every dot placement radius from $14$ to $18\,\mathrm{nm}$ at the $60\,\mathrm{nm}$ pitch, i.e., across the operating band of the elementary structures. With the reverse or a random update order, the same model scores between $0.56$ and $0.94$, the order-independent coherence-vector model between $0.78$ and $0.83$, and the bistable model between $0.83$ and $0.94$ with any of its update orders, over the same radii. The cell keeps its state in a clocked feedback loop through nearly degenerate configurations, so the configuration in which a cell settles depends on how the simultaneous influences within an iteration or time step are resolved, and the sequential order happens to resolve them as intended. Part of the remaining difference is the orientation of the zero state: of the nine truth-table rows in which the coherence-vector and the sequential ICHA results differ at the nominal geometry, five differ only between C and D, which are the same ternary value. Sequential ternary circuits should therefore be verified with several update orders and with an order-independent model. The framework supports both, because the update order is an ordinary model setting that the robustness engine can sweep (Section~\ref{sec:simulation}).

\subsection{Exact reference for the ICHA model}
\label{sec:val-exact}

The ICHA model is a mean-field approximation: every cell is computed in the average potential of the other cells, so the correlations between the electrons of different cells are neglected (Section~\ref{sec:icha}). It was introduced for lines of four-dot cells \citep{lent1993lines}, and full-basis calculations confirmed it for four-dot wires \citep{larue2013stray}, but no such check exists for eight-dot cells. We therefore compared QCACore's ICHA model with the exact ground state of the same Hamiltonian for the smallest system with intercellular correlations: a fixed driver cell with polarization $P_d$ followed by two quantum cells A and B in a line. The exact calculation diagonalizes the coupled two-cell Hamiltonian in the product basis of both cells ($n^4$ states, i.e., $256$ for four-dot and $4{,}096$ for eight-dot cells) with the same tunneling, on-site and Coulomb terms and background charges as Eqs.~(\ref{eq:hamilton-cell})--(\ref{eq:hamilton-inter}), but without the mean-field decomposition of the interaction between A and B. It was written independently of QCACore, in Python with NumPy and SciPy, and is part of the validation harness. As a check of this reimplementation, a Hartree iteration on the same Hamiltonian reproduced QCACore's polarizations to six decimals at $488$ of $504$ points. The other $16$ lie at $P_d = 0$ or $|P_d| = 0.1$, where the self-consistent equations have several solutions and the two implementations start from different states.

\begin{figure*}
\centering
%% pgfplots source: figures/src/Figure_14.tex (compile it as the main document to regenerate the PDF)
\includegraphics{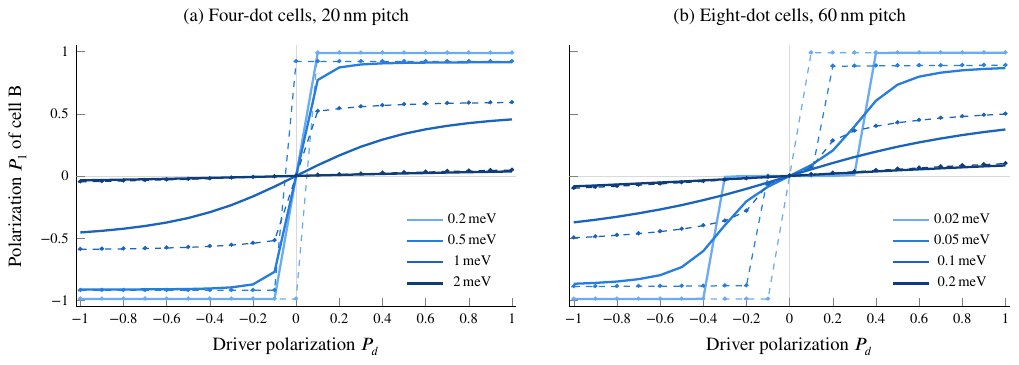}
\caption{Polarization $P_1$ of cell B in a line of a fixed driver cell and two quantum cells, as a function of the driver polarization $P_d$, for four tunneling energies: exact ground state of the two coupled cells (solid lines) and the ICHA model of QCACore (dashed lines with dots). At $P_d = 0$ the Hartree iteration breaks the symmetry and settles in one of the polarized states. (a) Four-dot cells ($20\,\mathrm{nm}$ pitch). (b) Eight-dot cells ($60\,\mathrm{nm}$ pitch), driven along $P_1$.}
\label{fig:exact}
\end{figure*}

Figure~\ref{fig:exact} shows the polarization of cell B for $21$ driver polarizations and four tunneling energies, from the hold phase to the start of the switching phase of the clock. With a weak tunneling energy (hold phase) and a strong one, the two calculations agree to within $10^{-3}$ and $0.02$, respectively, for every driver with $|P_d| \geq 0.5$. In between, where the cells switch, the Hartree approximation overestimates the polarization by up to $0.24$ for four-dot and $0.20$ for eight-dot cells, because the mean field sharpens the nonlinear response of a cell to its neighbors. The decoded state, i.e., the dominant polarization component and its sign, is the same in both calculations for every driver with $|P_d| \geq 0.4$ wherever the exact polarization exceeds $0.05$. Weakly polarized drivers are different for eight-dot cells: for $|P_d| \leq 0.3$ and weak tunneling, the exact ground state of the two cells is a correlated configuration along the second polarization axis ($P_2 \approx +1$ in cell A and $-1$ in cell B), which the Hartree iteration, following the driver, does not reach. The ICHA model is therefore accurate for circuits driven by fully polarized inputs, as in all studies of this paper, whereas weakly driven eight-dot cells call for a correlated treatment.

%% ===========================================================================
\section{Illustrative robustness study}
\label{sec:usecase}

\begin{figure*}
\centering
\includegraphics[width=\textwidth]{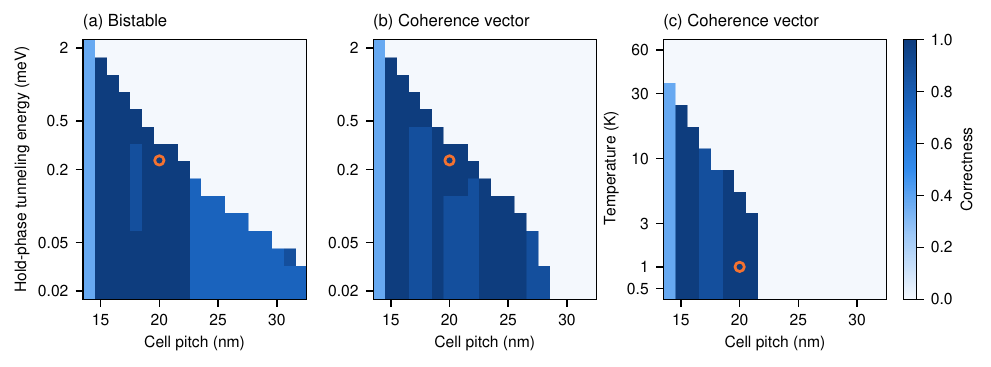}
\caption{Correctness of the majority gate \texttt{USE\_MAJ\_classic} imported from QCADesigner as a function of the cell pitch and (a, b) the tunneling energy in the hold phase of the clock or (c) the temperature, simulated with (a) the bistable and (b, c) the coherence-vector model. The circles mark QCADesigner's defaults ($20\,\mathrm{nm}$, $0.237\,\mathrm{meV}$, $1\,\mathrm{K}$).}
\label{fig:usecase}
\end{figure*}

To illustrate how interoperability, interchangeable models and the robustness engine combine, we determined the operating region of a QCADesigner benchmark circuit, the majority gate \texttt{USE\_MAJ\_classic}, as a function of the cell pitch and of two physical parameters that a QCADesigner user normally keeps at their defaults: the tunneling energy in the hold phase of the clock and the temperature. The design was imported unchanged, and three sweeps were defined in the robustness view: the cell pitch (\texttt{geometry.cell\_size}, which scales all cell positions) from $14$ to $32\,\mathrm{nm}$ against the hold-phase tunneling energy (\texttt{clock.amplitude\_min}, $0.02$ to $2\,\mathrm{meV}$ on a logarithmic grid) for the bistable and the coherence-vector model, and the cell pitch against the temperature (\texttt{model.temperature}, $0.5$ to $60\,\mathrm{K}$), a parameter that only the coherence-vector model has. Every variant was scored against the truth table of the nominal design (the \emph{reference} behavior of Section~\ref{sec:robustness-view}), with a clock delay of one period for the output. The $798$ variants took about four minutes on two cores with the command-line tool (Fig.~\ref{fig:usecase}). The same hold-energy sweep of three further circuits (Table~\ref{tab:usecase}) took another seven minutes.

Both models show the same boundary for the hold energy: the larger the pitch, the weaker the coupling between the cells and the lower the tunneling energy at which a cell still latches its neighbors' state. At the nominal pitch of $20\,\mathrm{nm}$, the gate operates correctly up to a hold energy of $0.28\,\mathrm{meV}$ but fails at $0.39\,\mathrm{meV}$, so the boundary lies only $17$ to $63\,\%$ above QCADesigner's default ($0.237\,\mathrm{meV}$). The temperature sweep shows a second, physically independent limit: at the nominal pitch the gate operates up to $5\,\mathrm{K}$ and fails at $7\,\mathrm{K}$, at $15\,\mathrm{nm}$ up to $20\,\mathrm{K}$, which quantifies how strongly operation at higher temperatures depends on further miniaturization. At $14\,\mathrm{nm}$, the gate fails in both models. Isolated variants with a correctness of $0.875$ differ from the nominal design only in the last row, which belongs to the settling period after the input sequence, when the inputs are unpolarized.

The two models differ beyond a pitch of $22\,\mathrm{nm}$. There, the bistable model never reproduces all eight rows: at every hold energy, its output follows input $b$, whose wire ends in line with the output wire, instead of the majority (correctness $0.75$). The coherence-vector model still decodes the majority up to $26\,\mathrm{nm}$ at low hold energies. The bistable model finds the state of every sample by iterating to a self-consistent solution from the previous sample's state, and with weak coupling and a small hold energy several such solutions exist. The coherence-vector model follows the state continuously in time and selects the majority. As in Section~\ref{sec:val-results}, an input wire in line with the output makes a layout sensitive to the model.

To see whether these observations generalize, we repeated the hold-energy sweep for three further benchmark circuits (Table~\ref{tab:usecase}). The hold-energy limit at the nominal pitch is the same for all four circuits, between $0.28$ and $0.39\,\mathrm{meV}$, in both models, so it is set by the cell and the pitch rather than by the layout. The largest operable pitch, in contrast, depends on the circuit and on the model, and neither model is uniformly more tolerant: the bistable model keeps the AND gate and the inverter operating up to $31$ and $29\,\mathrm{nm}$, but the coherence-vector model only up to $28$ and $23\,\mathrm{nm}$, whereas for both majority gates the order is reversed, because their outputs follow the in-line input in the bistable model beyond $22\,\mathrm{nm}$.

\begin{table}
\centering
\caption{Operating limits of four QCADesigner-E benchmark circuits imported into QCAForge: the hold-phase tunneling energy at the nominal pitch of $20\,\mathrm{nm}$ up to which (and from which on) the circuit fails, and the range of cell pitches in which it operates correctly at some hold energy between $0.02$ and $2\,\mathrm{meV}$, for the bistable (B) and the coherence-vector (CV) model.}
\label{tab:usecase}
\footnotesize
\setlength{\tabcolsep}{4pt}
\begin{tabular}{@{}l c c c@{}}
\toprule
 & Hold energy at $20\,\mathrm{nm}$ & \multicolumn{2}{c}{Operable pitch (nm)} \\
\cmidrule(l){3-4}
Circuit & correct / failing (meV) & B & CV \\
\midrule
\texttt{USE\_MAJ\_classic} & $0.28$ / $0.39$ & $15$--$22$ & $15$--$26$ \\
\texttt{SQUARE\_MAJ} & $0.28$ / $0.39$ & $15$--$22$ & $15$--$26$ \\
\texttt{USE\_and} & $0.28$ / $0.39$ & $15$--$31$ & $15$--$28$ \\
\texttt{USE\_inv} & $0.28$ / $0.39$ & $16$--$29$ & $16$--$23$ \\
\bottomrule
\end{tabular}
\end{table}

\begin{figure}
\centering
%% pgfplots source: figures/src/Figure_16.tex (compile it as the main document to regenerate the PDF)
\includegraphics{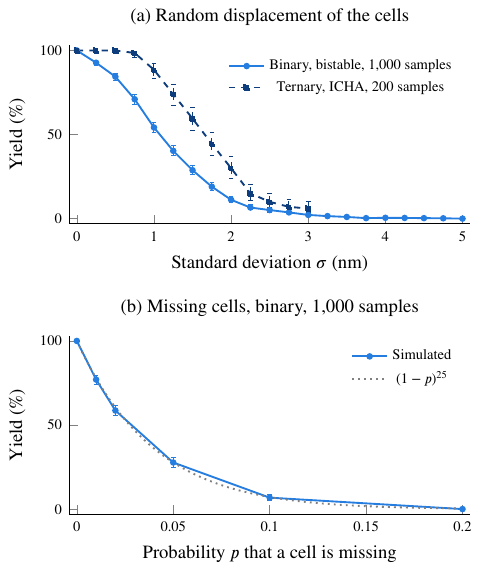}
\caption{Monte Carlo yield (fraction of samples that are correct in every input combination) with $95\,\%$ Wilson intervals. (a) The binary majority gate \texttt{USE\_MAJ\_classic} ($20\,\mathrm{nm}$ pitch, bistable model, hold energy $0.03\,\mathrm{meV}$) and the ternary majority gate of Section~\ref{sec:cross-model} ($60\,\mathrm{nm}$ pitch, ICHA model) with normally distributed cell displacements. (b) The binary gate with randomly removed cells. The dotted line is the probability that none of its $25$ cells other than the inputs and the output is missing.}
\label{fig:mc}
\end{figure}

Fabrication defects are studied in the same way. With a hold energy of $0.03\,\mathrm{meV}$, well inside the operating region of Fig.~\ref{fig:usecase}(a), we displaced the cells of \texttt{USE\_MAJ\_classic}, except for the inputs, by normally distributed offsets with standard deviations $\sigma$ from $0$ to $5\,\mathrm{nm}$ in steps of $0.25\,\mathrm{nm}$ and, in a second study, removed each of its $25$ cells other than the inputs and the output with a probability $p$ from $0$ to $0.2$, simulating $1{,}000$ Monte Carlo samples per level with the bistable model (Fig.~\ref{fig:mc}). The $27{,}000$ variants took $51\,\mathrm{s}$ on the two-core virtual machine and gave identical results on FRIDA (Section~\ref{sec:hpc}). The yield drops from $93\,\%$ at $\sigma=0.25\,\mathrm{nm}$ to $54\,\%$ (95\,\% confidence interval $51$--$57\,\%$) at $1\,\mathrm{nm}$, $11\,\%$ at $2\,\mathrm{nm}$ and below $1\,\%$ from $3.75\,\mathrm{nm}$ on, whereas the mean correctness over all samples only falls to $0.90$ at $1\,\mathrm{nm}$ and to $0.42$ at $5\,\mathrm{nm}$. A random displacement of $5\,\%$ of the cell pitch thus makes almost half of the gates fail in at least one input combination, which the mean correctness alone would hide. The number of samples matters: the first $50$ samples of each level, a study of a few seconds, estimate the yield at $2\,\mathrm{nm}$ as $28\,\%$ ($18$--$42\,\%$), well above the value obtained from $1{,}000$ samples. A missing cell is even more critical: at every probability, the yield agrees within its confidence interval with the probability $(1-p)^{25}$ that no cell is missing, i.e., practically every missing cell breaks the gate. For the ternary majority gate of Section~\ref{sec:cross-model} (ICHA model, $60\,\mathrm{nm}$ pitch, $200$ samples per level, $3.7$ core-hours on FRIDA), the yield stays at $100\,\%$ up to $\sigma=0.5\,\mathrm{nm}$ and falls to $89\,\%$ at $1\,\mathrm{nm}$, $30\,\%$ at $2\,\mathrm{nm}$ and $6\,\%$ at $3\,\mathrm{nm}$. It reaches $50\,\%$ at $\sigma \approx 1.7\,\mathrm{nm}$, against $1.1\,\mathrm{nm}$ for the binary gate, i.e., at $2.8\,\%$ instead of $5.4\,\%$ of the pitch. As the two gates differ in cell type, model and operating point, this is no general comparison of the two logics. Systematic fault-tolerance studies of larger ternary circuits are beyond the scope of this paper.

Such a study, which would require hundreds of hand-edited layouts and manually started simulations in QCADesigner, is defined in a few minutes, runs unattended and stores every variant with its provenance. The same engine was used for robustness and fault-tolerance studies of ternary building blocks with tens of thousands of simulations on an HPC cluster (Section~\ref{sec:hpc}).

%% ===========================================================================
\section{Performance}
\label{sec:performance}

\subsection{Comparison with QCADesigner}
\label{sec:perf-qcad}

The last two columns of Table~\ref{tab:validation} compare the duration of the coherence-vector simulations of the benchmark in QCADesigner and in QCAForge, measured on the same machine (one core of a virtual machine with an Intel Xeon processor at $2.1\,\mathrm{GHz}$) as the wall-clock time of the headless QCADesigner program and of \texttt{qca-sim sim}, including reading the design and writing the results. Every simulation was run three times, and the table lists the medians (on the shared virtual machine, the three runs of a simulation differed by up to $40\,\%$, but even the slowest QCAForge run of every circuit was at least $1.5$ times faster than the fastest QCADesigner run). Both tools integrate the same $700{,}000$ time steps of $0.1\,\mathrm{fs}$; QCAForge stores $100$ samples per clock period, QCADesigner $3{,}000$ samples per simulation. QCAForge, restricted to one thread, is $2.1$ to $3.2$ times faster on every circuit and needs $60$ instead of $164\,\mathrm{s}$ for the whole benchmark, although it also computes the energy flows of Eq.~(\ref{eq:cv-energy}) in every time step. The bistable simulations are short in both tools: QCAForge needs $0.53\,\mathrm{s}$ and QCADesigner $1.9\,\mathrm{s}$ for the whole benchmark, most of it for the two full adders ($0.12$ and $0.15\,\mathrm{s}$ in QCAForge with $100$ samples per clock period and in-place updates, $0.38$ and $0.50\,\mathrm{s}$ in QCADesigner with its $12{,}800$ samples and random cell order). With the same $12{,}800$ samples and the sequential order, QCAForge needs $0.7\,\mathrm{s}$ for \texttt{USE\_FullAdder} and QCADesigner $0.15\,\mathrm{s}$. Most of this difference lies in the convergence test: QCADesigner overwrites its stability flag with the result of every cell, so that an iteration whose last cell has converged ends the loop, and it performs $1.2$ iterations per sample, whereas QCAForge iterates until every cell has converged and performs $2.8$. On large layouts, QCADesigner's early exit falsifies its outputs (Section~\ref{sec:val-large}). The bistable model keeps the states and couplings of all cells in flat arrays and updates them without allocating memory, in a fixed order of floating-point operations, which keeps the results bit-identical between runs and for any number of threads (Section~\ref{sec:hpc}). The measurements were made on a shared cloud virtual machine. Absolute times on a workstation will be shorter, but both tools ran under identical conditions.

\subsection{ICHA simulations of ternary structures}
\label{sec:perf-icha}

With the sequential update order used here, a single ICHA simulation runs on one thread, and the robustness engine parallelizes a sweep across its independent variants with a pool of worker threads. Table~\ref{tab:sim-times} lists the duration of a single simulation of elementary ternary structures (Section~\ref{sec:cross-model}) over a sweep of the cell pitch ($50$ to $150\,\mathrm{nm}$) and the dot placement radius ($14$ to $30\,\mathrm{nm}$), with $20$ samples per input combination, a tolerance of $10^{-6}$ and at most $1{,}000$ iterations per sample, on the same virtual machine with two worker threads. The run time grows with the number of cells and, above all, with the number of input combinations (four for the wires and the inverter, 27 for the majority gates, whose simulations take about ten times longer than those of the wire), and it depends on the geometry: variants close to an operating boundary converge slowly, which produces the long tails of the distributions (e.g., a maximum of $20\,\mathrm{s}$ against a median of $2.8\,\mathrm{s}$ for the majority gate). The iteration limit bounds these tails, and the convergence report flags the two variants of the diagonal majority gate that reached it (both with overlapping dots at a pitch of $50$ and $55\,\mathrm{nm}$). Computing only the ground state pays off: with a dense solver that computes all eigenpairs of every cell by a Schur decomposition, as in earlier versions of QCACore, the same sweeps took $2.2$ to $10.8$ times as much CPU time, $5.1$ times as much in total, and gave the same truth table for all $1{,}000$ variants except two physically invalid wire variants with overlapping dots. The gain is largest for large designs: one simulation of the $66$-cell ternary flip-flop of Section~\ref{sec:hpc} took $32$ minutes with the dense solver and takes $46\,\mathrm{s}$ with the Lanczos method, with the same truth table. With the simultaneous update order, the cells of an iteration are diagonalized in parallel. A simulation of the majority gate in this order took $21\,\mathrm{s}$ on two threads instead of $36\,\mathrm{s}$ on one, with identical results.

\begin{table*}
\centering
\caption{Duration of a single ICHA simulation (in seconds) over the global cell-geometry sweep, with the settings of Section~\ref{sec:perf-icha} (QCASim 1.4.0, two-core virtual machine, two worker threads).}
\label{tab:sim-times}
\begin{tabular}{l r r r r r r}
\toprule
Structure & Variants & Mean & Median & Min & Max & Std.\ dev. \\
\midrule
Wire & 189 & $0.30$ & $0.24$ & $0.07$ & $2.21$ & $0.19$ \\
Clocked wire & 189 & $0.50$ & $0.41$ & $0.07$ & $1.99$ & $0.27$ \\
Inverter & 189 & $0.94$ & $0.65$ & $0.33$ & $6.10$ & $0.78$ \\
Majority gate & 189 & $3.69$ & $2.78$ & $0.21$ & $20.16$ & $2.10$ \\
Diagonal majority gate & 189 & $2.60$ & $2.15$ & $1.46$ & $13.71$ & $1.51$ \\
Memorizing cell & 55 & $6.50$ & $5.08$ & $3.11$ & $19.46$ & $3.75$ \\
\bottomrule
\end{tabular}
\end{table*}

\subsection{Scaling to high-performance computing}
\label{sec:hpc}

\begin{figure}
\centering
\includegraphics[width=\columnwidth]{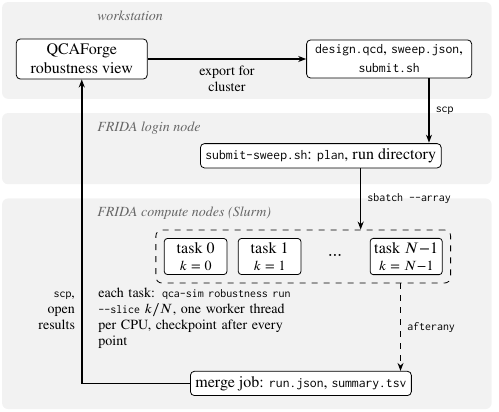}
\caption{Robustness studies on the FRIDA cluster. A sweep exported from the robustness view is submitted on the login node as a Slurm job array. Each task simulates every $N$-th point of the grid with one worker thread per allocated CPU and checkpoints its progress, and a dependent job merges the partial results into a run file that opens in the robustness view.}
\label{fig:hpc-workflow}
\end{figure}

Because the variants of a sweep are fully independent, robustness studies are embarrassingly parallel. Their wall-clock time is essentially the total CPU time divided by the number of available cores, plus the duration of the slowest variant. Larger studies quickly exceed a workstation. Full-resolution geometry grids ($d$ from $50$ to $150\,\mathrm{nm}$ in steps of $3.125\,\mathrm{nm}$ and $r$ from $14$ to $24\,\mathrm{nm}$ in steps of $0.5\,\mathrm{nm}$, i.e., $33 \times 21 = 693$ variants per structure) amount to roughly $2.4$ core-hours for the six structures of Table~\ref{tab:sim-times} ($3.5$ on the shared cluster node of Table~\ref{tab:frida}), and a ternary toggle flip-flop with reset of $66$ cells is more expensive: one ICHA simulation of its $66$ cells over the $18$ input vectors of its command sequence takes $46\,\mathrm{s}$ at the nominal geometry and longer near the operating boundaries, so a modest $13 \times 7$ geometry sweep needs $1.7$ core-hours, and displacement maps of all of its cells or Monte Carlo studies of random defects with hundreds of samples per defect level require hundreds. Such studies are an ideal workload for a cluster such as FRIDA, the Slurm-managed computing infrastructure of the University of Ljubljana, Faculty of Computer and Information Science \citep{frida,rdcfri}. We therefore implemented a workflow for executing robustness studies on Slurm clusters. Fig.~\ref{fig:hpc-workflow} gives an overview.

\paragraph{One engine for the GUI, the CLI tool and the cluster}
The robustness engine is part of QCACore (module \texttt{analysis::robustness}), where it serves both the robustness view and the subcommand \texttt{qca-sim robustness} of the CLI tool, with the actions \texttt{plan} (validate a design and sweep configuration without simulating and report the size of the sweep), \texttt{run}, \texttt{merge} and \texttt{summary}. A run can be restricted to a \emph{slice} $k/N$ of the parameter grid, i.e., to the points whose row-major index $i$ satisfies $i \bmod N = k$. Interleaving the slices instead of cutting the grid into contiguous blocks spreads the slowly converging variants near the operating boundaries, which cluster in the grid, evenly over the slices. Inside a Slurm job array the slice and the number of worker threads are taken from the array task and from its CPU allocation. Every finished point is appended to a checkpoint file, so that a task that reaches its time limit, is preempted or fails with its node continues where it stopped when it is submitted again, and a task whose run file already exists terminates immediately; reruns are therefore idempotent. The \texttt{merge} action combines the partial run files into a single run file after checking that all of them belong to the same sweep (parameters and their values, expected behavior, thresholds, clock delays, simulation model, input and output cells, and reference truth table), reports missing grid points, and records the provenance of every slice (node, Slurm job identifier, wall time) together with the total simulation time. The run file is the same as that of the desktop application, so the result opens directly in the robustness view. The view also opens several partial run files at once and merges them with the same QCACore function, which allows a sweep to be inspected while it is still running.

\paragraph{Reproducibility}
Splitting a sweep is only legitimate if its result does not depend on how it is split. QCACore therefore processes the cells of a design and their neighbors in a fixed order, so that the order of the floating-point sums over neighboring cells, and hence every bit of the simulated polarizations is fixed, which matters for near-degenerate variants close to an operating boundary. Where a simulation uses several threads, every cell is computed from the states of the previous iteration or time step, so that the result does not depend on the number of threads either. The simulated polarizations are thus bit-for-bit identical between runs and processes (for the same build on the same platform), and a sweep that is sliced, interrupted and resumed produces exactly the same points as a single-process run. The continuous integration pipeline checks this on every change. In practice, the results do not depend on the platform either. The FRIDA runs below, made with the statically linked release binary of QCASim 1.4.0, reproduced on an AMD-based node the correctness values and truth tables of the global geometry sweeps of five elementary structures and of the ternary memorizing cell ($1{,}000$ variants) computed on the Intel-based virtual machine, and the same variants, simulated again with the aarch64 binary on a Grace Hopper node, gave identical results as well.

\paragraph{Deployment and job submission}
The Slurm scripts are distributed with QCASim (directory \texttt{hpc/frida}, which also contains a step-by-step guide). FRIDA does not provide environment modules and runs containerized jobs through Enroot and Pyxis. Access to its login node is protected by multi-factor authentication through Teleport. Each tagged QCASim release provides statically linked Linux binaries for the x86-64 nodes and for the ARM-based Grace Hopper nodes, which run on every node without any installation, as well as a container image that the jobs can use instead. Both pin the exact QCACore version, which is recorded in every QCS file and run directory. A sweep is prepared in the robustness view of the desktop application, whose \emph{Export for cluster} action writes the nominal design, the sweep configuration and a submission script, or written by hand as a small JSON file with \texttt{start:stop:step} ranges. On the login node, \texttt{submit-sweep.sh} validates the sweep with \texttt{qca-sim robustness plan}, creates a run directory in the shared workspace with copies of the inputs, and submits a job array with one task per slice (by default about four grid points per allocated CPU) followed by a merge job that depends on the whole array (\texttt{afterany}), so that missing points of failed tasks are reported rather than silently dropped; \texttt{-{}-resume} resubmits only the unfinished tasks, which continue from their checkpoints. Studies consisting of many sweeps --- several circuits, several parameter pairs, defect variants --- are described by a table with one sweep per line and submitted with \texttt{submit-campaign.sh}, which adds a final job that collects one line of statistics per sweep (correctness, missing and failed points, CPU time). A complete robustness campaign of ternary building blocks, including these full-resolution grids and a geometry sweep of the ternary flip-flop with reset, is provided as such a table in the QCAForge repository, as is a study of the cell update orders of the ICHA model (Section~\ref{sec:simulation}). Listing~\ref{lst:frida} summarizes a session. Workflows built on the Python scripts are supported by a further job script that simulates a list of generated designs with \texttt{qca-sim sim}, several at a time per array task. The scripts use only standard Slurm features and run unchanged on other clusters. They were tested on a single-node Slurm installation (version 23.11), including canceled tasks that were resumed from their checkpoints. The merged results were identical to single-process runs. On FRIDA they were used for the campaigns reported below, and the resumption was tested again: four of the eight single-CPU tasks of a full-resolution grid (the diagonal ternary majority gate, $693$ points) were canceled two minutes after they had started, when $66$ to $68$ of their $87$ points were finished; the merge job reported the $348$ missing points, \texttt{-{}-resume} resubmitted only the four tasks, which continued from their checkpoints, and the merged run was identical, point for point, to the uninterrupted run of the same sweep in the campaign.

\begin{lstlisting}[float=tb, basicstyle=\ttfamily\scriptsize, columns=fullflexible, keepspaces=true, frame=lines, caption={A robustness study on FRIDA (lines starting with \texttt{\#} are comments).}, label=lst:frida]
# once, on the login node (ssh login-frida.rdc.si via tsh)
git clone https://github.com/mihajanez/QCASim.git ~/QCASim
~/QCASim/hpc/frida/install.sh    # or --build

# a sweep exported by QCAForge (design.qcd, sweep.json,
# submit.sh), copied to the shared workspace
cd /shared/workspace/<account>/ff-cell_size-dot_radius
./submit.sh
#   ff: 91 points in 6 tasks x 16 CPUs on partition amd
#   sweep job array: <id>    merge job: <id>
squeue --me
~/QCASim/hpc/frida/submit-sweep.sh --resume <run dir>

# a campaign: one sweep per line of a table
~/QCASim/hpc/frida/submit-campaign.sh frida-campaign.tsv
\end{lstlisting}

\paragraph{Performance on FRIDA}
Both campaign tables of the QCAForge repository --- a robustness and fault-tolerance study of ternary building blocks with the full-resolution grids and the flip-flop sweep, and a study of the cell update orders of the ICHA model (Section~\ref{sec:simulation}) --- were submitted together, with the unmodified scripts and the release binary of QCASim 1.4.0, to the \texttt{amd} partition of FRIDA, whose node provides $384$ virtual CPUs. Table~\ref{tab:frida} lists the measured cost. All $15{,}992$ simulations completed without failed or missing points, and every sweep reproduced the correctness statistics (fully correct variants and mean accuracy) of an earlier execution of the same campaigns with QCASim 1.0, whose ICHA model still used the dense eigensolver of Section~\ref{sec:perf-icha}, while the simulation time fell from $129.3$ to $30.5$ core-hours. Point by point, the truth tables of only $4$ of the $5{,}523$ variants of the first campaign differ: three physically invalid wire variants with overlapping dots and one variant of the diagonal majority gate close to an operating boundary (correctness $0.56$ instead of $0.59$). The largest share of it, $19.2$ core-hours, is now spent on the sweeps with the simultaneous update order. The flip-flop, which dominated the earlier execution with $51$ core-hours and a slowest task of $44\,\mathrm{min}$, needs $1.7$ core-hours, and no array task ran longer than $3.7\,\mathrm{min}$. Since a study with $W$ core-hours of simulation time completes on $n$ cores in roughly $W/n$ hours, but never faster than its slowest variant, both campaigns need only minutes of a free node, whereas the two-core virtual machine would need about half a day. In this execution, however, the node was shared with jobs of other users ($15$ jobs were queued on the partition at submission): jobs of the two campaigns were running during $25$ and $35\,\mathrm{min}$ in total, but the campaigns finished $8.5$ and $8.8$ hours after submission, and the second waited $8.1$ hours for its first task to start. A single simulation on the fully loaded node took about $1.4$ times as long as on the virtual machine, presumably because the node runs two hardware threads on every physical core. On a Grace Hopper node (partition \texttt{nxt}, $72$ cores), the $1{,}000$ variants of the platform comparison above took about half as long per simulation as on the shared AMD node and $0.7$ to $0.8$ times as long as on the virtual machine.

\begin{table}
\centering
\caption{Robustness campaigns executed on the \texttt{amd} partition of FRIDA with QCASim 1.0 (dense ICHA eigensolver) and QCASim 1.4.0: number of sweeps and simulations, total simulation time and duration of the longest array task.}
\label{tab:frida}
\footnotesize
\setlength{\tabcolsep}{2.5pt}
\begin{tabular}{@{}l r r r r r r@{}}
\toprule
 & & & \multicolumn{2}{c}{Core-h} & \multicolumn{2}{c@{}}{Longest (min)} \\
\cmidrule(lr){4-5}\cmidrule(l){6-7}
Study & Sweeps & Sim. & 1.0 & 1.4 & 1.0 & 1.4 \\
\midrule
Building blocks & $15$ & $1{,}273$ & $4.3$ & $0.9$ & $4.0$ & $0.6$ \\
Full-resolution grids & $6$ & $4{,}158$ & $12.0$ & $3.5$ & $1.9$ & $0.7$ \\
Flip-flop, nominal & $1$ & $1$ & $0.4$ & $0.02$ & $23.4$ & $0.9$ \\
Flip-flop, $13 \times 7$ grid & $1$ & $91$ & $50.6$ & $1.7$ & $43.9$ & $3.7$ \\
Update orders & $48$ & $10{,}469$ & $62.0$ & $24.4$ & $28.0$ & $2.7$ \\
\midrule
Total & $71$ & $15{,}992$ & $129.3$ & $30.5$ & & \\
\bottomrule
\end{tabular}
\end{table}

\begin{figure}
\centering
%% pgfplots source: figures/src/Figure_18.tex (compile it as the main document to regenerate the PDF)
\includegraphics{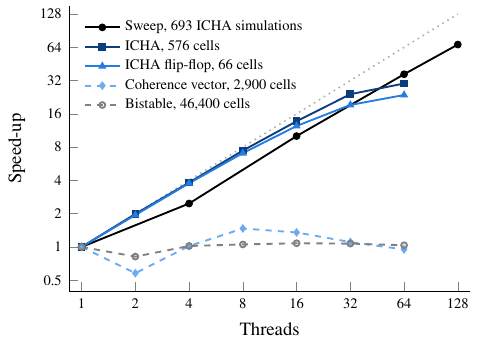}
\caption{Speed-up on the AMD node of FRIDA as a function of the number of threads: a sweep of $693$ ICHA simulations (the full-resolution grid of the ternary majority gate) in one array task, and single simulations of four designs (ICHA and bistable models with the simultaneous update). The dotted line is the ideal speed-up.}
\label{fig:scaling}
\end{figure}

\paragraph{Strong scaling}
To measure the scaling of the engine itself, the $693$-point full-resolution grid of the ternary majority gate was run as a single array task with $1$ to $128$ threads and as $4$, $16$ and $128$ tasks with $128$ CPUs in total (Fig.~\ref{fig:scaling}). Every configuration gave the same correctness values. The wall time fell from $34.7\,\mathrm{min}$ on one CPU to $57\,\mathrm{s}$ on $64$ and $31\,\mathrm{s}$ on $128$ CPUs, a speed-up of $68$ (parallel efficiency $53\,\%$). The loss of efficiency comes mostly from slower simulations rather than from the distribution of the work: the total simulation time grew from $0.58$ core-hours with one thread to $0.91$--$0.94$ core-hours with $4$ to $128$ threads, presumably because the threads share physical cores and the processor lowers its clock under load, and relative to this simulation time the $128$ threads reached $86\,\%$ of the ideal wall time, the remainder being the slowest variants at the end of the run. Splitting the $128$ CPUs into $4$, $16$ or $128$ array tasks gave the same wall time ($30$ to $32\,\mathrm{s}$), so slicing a sweep adds no measurable overhead.

\paragraph{Threads within a simulation}
Within a single simulation, the simultaneous update of Section~\ref{sec:icha} makes the diagonalizations of all cells of an iteration independent of each other, and QCACore computes them in parallel (Section~\ref{sec:perf-icha}). We timed single simulations of four designs with $1$ to $64$ threads on the AMD node (Fig.~\ref{fig:scaling}): the ternary flip-flop with reset ($66$ cells) and $64$ tiled ternary majority gates ($576$ cells), both with the ICHA model and the simultaneous update, $100$ tiled binary majority gates with the coherence-vector model ($2{,}900$ cells), and $1{,}600$ tiled binary majority gates with the bistable model and the simultaneous update ($46{,}400$ cells). For every design, the simulated data were bit-for-bit identical for all thread counts. The ICHA model, which solves an eigenvalue problem for every cell, scales well: the $576$-cell circuit ran $24$ times faster on $32$ and $30$ times faster on $64$ threads ($944$ instead of $31\,\mathrm{s}$), and the flip-flop, whose $66$ cells limit the parallelism, $19$ and $24$ times faster ($198$ instead of $8.4\,\mathrm{s}$). For the bistable and coherence-vector models, the work per cell and step is presumably too small to outweigh the synchronization of the threads after every iteration or time step: their best speed-ups were $1.1$ (16 threads) and $1.5$ (eight threads), and more threads slowed them down again. Large ICHA simulations, such as long input sequences of sequential circuits, therefore profit from multithreading, whereas sweeps of all three models are parallelized most efficiently across their variants. In the longer term, FRIDA's GPU accelerators could be exploited by a batched implementation of the ICHA eigenvalue problem that solves the Hamiltonians of many cells or variants simultaneously.

%% ===========================================================================
\section{Limitations and future work}
\label{sec:limitations}

The framework works at the cell level. It provides neither logic synthesis nor automatic placement and routing, for which fiction and the Munich Nanotech Toolkit are established \citep{walter2019fiction,walter2024mnt}. All three models are mean-field models: the bistable and coherence-vector models reduce a cell to its polarization states, and the ICHA model neglects correlations between cells, which matters for weakly driven eight-dot cells (Section~\ref{sec:val-exact}). The results of the ICHA model for sequential circuits can depend on the order in which the cells are updated (Section~\ref{sec:cross-model}). The multi-modal generalization of the bistable model is heuristic and was compared only with the other two models, on elementary ternary structures and a memorizing cell. The density-matrix generalization of the coherence-vector model assumes that the clock couples all basis states of an eight-dot cell equally, which has not yet been compared with a model that resolves the individual tunneling paths. The quaternary interpretation of the eight-dot cell has so far been checked only for consistency with the ICHA model, as no independent reference exists. The energy estimates rest on the phenomenological relaxation of the coherence-vector model and were validated only for four-dot cells. For eight-dot cells they lack an independent reference. Only four-dot designs can be exchanged with QCADesigner, and gate-level layouts of fiction can be read only through its QCADesigner export. The energy dissipation is computed only by the coherence-vector model.

Future work will address run-time loading of separately compiled simulation models, the import of fiction's gate-level layouts, energy estimates for the bistable and ICHA models, an interface through which the desktop application submits sweeps to a QCASim service on a cluster and follows their partial results, and a GPU-accelerated implementation of the ICHA model.

%% ===========================================================================
\section{Conclusions}
\label{sec:conclusion}

This paper presented QCAForge, an open, modular and extensible framework for the design, simulation and analysis of binary and multi-valued quantum-dot cellular automata. A Rust simulation core is shared by a scriptable command-line tool and a cross-platform desktop application, two open formats (QCD for designs and QCS for self-contained results) turn every experiment into a reproducible artifact, and a logic modality interprets the same eight-dot cell as binary, ternary or quaternary logic. Three models share a common interface: a quantum-mechanical ICHA model and the bistable and time-dependent coherence-vector models of QCADesigner, which we generalized from two-state to multi-modal cells, the former through component-resolved kink energies and the latter through the equivalent density-matrix equation.

The framework reads and writes QCADesigner designs, and a reproducible harness compares it with QCADesigner on the same circuits and input sequences. On the 19 benchmark circuits of QCADesigner-E, the bistable and coherence-vector models reproduce all decoded outputs of the corresponding QCADesigner engines, with hold-phase polarizations that agree to within $1.5\times10^{-3}$, and the coherence-vector simulations run 2.1 to 3.2 times as fast. The energy dissipation estimated by the coherence-vector model reproduces QCADesigner-E's when evaluated in the same way, and converges to it as the time step decreases when evaluated so that the energy of every cell is conserved. The ICHA model agrees with QCADesigner's coherence-vector engine on 16 of the 19 circuits. Two of the three remaining differences arise because QCADesigner truncates the range of the interaction and vanish when the coherence-vector model uses a larger radius, and the third depends on the cell update order. On nine layouts of up to $7{,}872$ cells generated by fiction, QCAForge reproduces every logic function, whereas QCADesigner's bistable engine decodes up to $56\,\%$ of the outputs of six layouts wrongly, because its convergence test ends the iterations of a sample when the last updated cell has converged. Exact two-cell calculations show that the ICHA model gives the correct cell states for fully polarized drivers and overestimates the polarization only while cells switch. All three models give identical truth tables for elementary ternary structures, so that multi-valued designs can be checked quickly with the bistable model and followed in time with the coherence-vector model, whereas a ternary memorizing cell operates correctly only with one of the cell update orders of the ICHA model, which shows that sequential circuits need to be verified with several orders and models. Design checks before and convergence reports after every simulation flag results that rest on faulty layouts or unconverged iterations. Every numeric parameter is exported under a stable identifier, and one deterministic robustness engine sweeps these parameters, as well as random fabrication defects, interactively, on the command line and, as checkpointed Slurm job arrays, on HPC clusters, where the roughly $16{,}000$ simulations of the campaigns in this paper need $30$ core-hours and the results of x86-64 and aarch64 nodes agree. As an illustration, a sweep of an imported QCADesigner majority gate showed that the default clock energy of QCADesigner lies close to the operating boundary and quantified the temperature at which the gate fails, and a Monte Carlo study of the same gate showed that a random displacement of $5\,\%$ of the cell pitch makes almost half of the gates fail. These design choices, a separable numerical core, open self-describing formats, cross-validation against an established tool and a single deterministic sweep engine for interactive and cluster execution, carry over to simulation tools for other emerging technologies.

{\raggedright\printcredits\par}

\section*{Data and code availability}
The source code of the framework is openly available under the MIT license: the simulation core QCACore and the command-line tool QCASim, together with the Python analysis scripts, the Slurm workflow for HPC clusters (directory \path{hpc/frida}) and the validation harnesses of Section~\ref{sec:validation}, at \url{https://github.com/mihajanez/QCASim}, and the desktop application QCAForge at \url{https://github.com/mihajanez/QCAForge}. The framework is written in Rust (core, command-line tool and application back end) and TypeScript with Svelte (user interface). Installers of the desktop application are provided for Windows and Linux, and the command-line tool builds with the standard Rust toolchain on any platform supported by Rust. Its releases also provide statically linked binaries and a container image. The versions described in this paper, QCASim~v1.4.1 and QCAForge~v1.3.3, are archived on Zenodo \citep{qcasim_zenodo,qcaforge_zenodo} under the concept DOIs \href{https://doi.org/10.5281/zenodo.24393988}{10.5281/zenodo.24393988} and \href{https://doi.org/10.5281/zenodo.24394041}{10.5281/zenodo.24394041}, which resolve to the latest version. The results were computed with QCASim~v1.4.0 and v1.4.1, whose simulation code is identical. The validation harnesses (QCADesigner, QCADesigner-E, the fiction layouts and the exact two-cell reference) and the per-circuit results of Section~\ref{sec:validation} are part of the QCASim repository (directories \path{validation/qcadesigner}, \path{validation/fiction} and \path{validation/exact}); the designs, sweep configurations and run files of Section~\ref{sec:usecase} and of the model comparison on ternary structures of Section~\ref{sec:cross-model} are part of the QCAForge repository (directories \path{robustness-studies/qcadesigner}, \path{robustness-studies/ternary-models} and \path{robustness-studies/memory-cell-models}), as are the run files, summaries and job times of the FRIDA campaigns and tests of Sections~\ref{sec:usecase} and~\ref{sec:hpc} (directory \path{robustness-studies/results/frida-1.4.0}). Both repositories are included in the archived versions. The benchmark circuits are those distributed with QCADesigner-E.

\section*{Funding}
This work was supported by the Slovenian Research and Innovation Agency [research program number P2-0359] and the University of Ljubljana [UL VIP project KTTK21, contract number SN-ZRD/\allowbreak 22-27/\allowbreak 510]. The funding sources had no involvement in the study design; in the collection, analysis and interpretation of data; in the writing of the report; or in the decision to submit the article for publication.

\section*{Declaration of competing interest}
The authors declare that they have no known competing financial interests or personal relationships that could have appeared to influence the work reported in this paper.

\section*{Declaration of generative AI and AI-assisted technologies in the manuscript preparation process}
During the preparation of this work the authors used Claude (Anthropic) in order to translate, draft and edit the text and to write the LaTeX and TikZ code that typesets the figures and tables from the simulation data and designs provided by the authors. After using this tool, the authors reviewed and edited the content as needed and take full responsibility for the content of the published article.

\section*{Acknowledgments}
Computations were performed using the FRIDA supercomputing infrastructure at the Research Data Centre, Faculty of Computer and Information Science, University of Ljubljana.

%% ---------------------------------------------------------------------------
\bibliographystyle{elsarticle-num}
\bibliography{refs}

\end{document}